\documentclass[runningheads,envcountsame,envcountsect,orivec]{llncs}

\usepackage{graphicx}
\usepackage{textcomp}

\usepackage{xcolor}
\usepackage{xspace}
\usepackage{amsmath}
\usepackage[T1]{fontenc}
\usepackage{newtxtext}
\usepackage[varvw]{newtxmath}
\usepackage{microtype}
\usepackage[ruled]{algorithm}
\usepackage{booktabs} 
\usepackage{multirow}
\usepackage{array}
\usepackage{diagbox}
\usepackage{makecell}
\usepackage{algorithmic}
\usepackage{orcidlink}
\usepackage{threeparttable}
\usepackage{subcaption}
\usepackage{float}
\usepackage{placeins}

\usepackage{tikz}
\usetikzlibrary{arrows.meta,positioning,calc,shapes.geometric}
\usepackage{xurl}
\usepackage{hyperref}
\hypersetup{hidelinks,pdftitle={BLIP: Bernstein-Lifted Iterative p-ROA Verification for Stochastic Neural Control Systems with Nonsmooth Controllers},pdfauthor={XueZhou Tang, Yufeng Li}}
\renewcommand{\Description}[1]{%
  \stepcounter{Dfigchecks}%
  \immediate\write\DescriptionTexts{\arabic{Dfigchecks} (Fig. \thefigure) - \detokenize{#1}}%
}

\newcommand{\blip}{\textsc{BLIP}\xspace}
\newcommand{\ncss}{\textsc{NCSs}\xspace}
\newcommand{\ncs}{\textsc{NCS}\xspace}
\newcommand{\proa}{p-ROA\xspace}

\newcommand{\myvec}[1]{\boldsymbol{#1}}

\newcommand{\relu}{ReLU\xspace}

\spnewtheorem{assumption}{Assumption}{\bfseries}{\itshape}
\spnewtheorem*{qclemma}{Lemma}{\bfseries}{\itshape}

\begin{document}
\title{BLIP: Bernstein-Lifted Iterative \proa Verification for Stochastic Neural Control Systems with Nonsmooth Controllers}
\titlerunning{BLIP: Bernstein-Lifted Iterative \proa Verification}
\author{XueZhou Tang\inst{1} \and
Yufeng Li\inst{1,2}\thanks{Corresponding author: Yufeng Li.}}
\authorrunning{X. Tang and Y. Li}
\institute{School of Computer Engineering and Science, Shanghai University,\\
Shanghai 200444, China\\
\email{txz19980117@shu.edu.cn, liyufeng\_shu@shu.edu.cn}
\and
Shanghai Key Laboratory of Intelligent Connected Vehicle Cybersecurity,\\
Shanghai 200444, China}
\maketitle

\begin{abstract}

Certifying probabilistic regions of attraction (p-ROAs) 
for stochastic neural control systems with nonsmooth neural 
controllers is challenging. 
Physics-informed neural network (PINN) methods can yield less conservative 
p-ROA estimates by approximating stochastic Zubov solutions with a pair of 
local and outer certification. 
However, the nonsmooth activation functions in neural controllers, 
like \relu, can violate the 
smoothness assumptions of 
existing local second-order verification, 
while direct satisfiability modulo theories (SMT) encoding is costly. 
We present BLIP (Bernstein-Lifted 
Iterative p-ROA Verification), 
a sound abstraction-and-refinement framework using 
certified controller Taylor models (TMs) built through 
layerwise Bernstein approximation. Composing these TMs 
with stochastic plant dynamics provides generator upper 
bounds for local and outer certification. For difficult 
near-equilibrium tasks unresolved by these bounds, BLIP 
lifts controller remainders into auxiliary variables, 
yielding a smooth generator for second-order certification. 
Network-derived incremental quadratic constraints 
reintroduce certified state--remainder coupling 
lost during lifting, restricting spurious 
near-equilibrium combinations. 
Propagation-aware refinement selectively 
increases Bernstein orders at influential nodes, 
with Direct-SMT fallback. 
Combining verified local and outer certificates yields 
the certified p-ROA 
inner approximations without modifying the controller. 
Experiments on five benchmarks demonstrate 
successful certification and 
lower verification costs than Direct-SMT in
all completed whole-task comparisons.

\end{abstract}

\section{Introduction}

Neural-network controllers are increasingly 
deployed in autonomous and 
cyber-physical systems 
\cite{liu2023modeling,saunders2024autonomous,abu2022deep}, 
where process noise and disturbances 
motivate formal verification of 
stochastic neural control systems (\ncss) 
\cite{nisio2015stochastic,zhang2022neural,dai2021lyapunov,wu2023neural}. 
Existing barrier- and supermartingale-based methods provide 
probabilistic safety, reach-avoid-stay, 
and almost-sure stability guarantees 
\cite{meng2024stochastic,lechner2022stability,neustroev2025neural,zhi2024unifying}. 
However, reach-avoid-stay need not imply convergence to a 
designated equilibrium, while almost-sure 
stability alone does not quantify 
attraction probabilities below one. 
Probabilistic regions of attraction 
(p-ROAs) instead identify initial states 
whose convergence probability 
meets a prescribed threshold \cite{camilli2000characterization,su2025verifying}. 

While sum-of-squares (SOS) methods based on semidefinite programming
(SDP) construct polynomial 
Lyapunov certificates \cite{hafstein2018lyapunov,giesl2025piecewise}, their 
estimates of the region of attraction (ROA) can be
conservative \cite{liu2025physics}. 
Physics-informed neural network (PINN) methods instead approximate
Zubov solutions with expressive neural
candidates \cite{liu2025physics,su2025verifying}. Since 
these candidates require formal verification and 
may fail near the equilibrium, prior work 
combines local quadratic and 
outer PINN certificates to derive the certified 
\proa inner approximation \cite{su2025verifying}. 

Extending this approach to 
nonsmooth neural controllers poses two 
challenges. For a local quadratic 
Lyapunov function \(V_P\), the generator 
satisfies \(\mathcal{L}_{\mathcal{M}}V_P(\myvec{x})=O(\|\myvec{x}\|_2^2)\) 
near the origin, making second-order 
analysis natural for local decrease. 
However, nonsmooth controllers such as 
ReLU networks do not guarantee 
the required smoothness \cite{jiang2019target,bai2022relu}. 
Direct-SMT encoding also couples piecewise 
activation constraints with nonlinear 
plant dynamics, increasing verification cost. 
Both sound near-equilibrium reasoning and efficient 
local and outer certification are therefore needed. 

\blip (Bernstein-Lifted Iterative p-ROA Verification) 
addresses these challenges using certified 
Bernstein controller Taylor models (TMs) 
\cite{berz1998verified,huang2022polar,wang2023polar}. 
Composing these TMs with stochastic plant dynamics yields 
generator upper bounds for local and outer 
verification. 
For near-equilibrium local cells unresolved by
these bounds, \blip 
lifts controller remainders into 
auxiliary variables and uses 
network-derived incremental quadratic 
constraints (QCs) to restore certified 
state--remainder coupling lost 
during lifting, enabling radial 
second-order generator verification 
\cite{fazlyab2019efficient,hashemi2021certifying}. 
Remaining cells undergo propagation-aware Bernstein refinement 
and, if needed, Direct-SMT fallback.
Combining verified local and outer certificates yields
the certified p-ROA 
inner approximations without modifying the controller. 

\paragraph{Contributions.}
Our main contributions are summarized as follows:

\begin{itemize}
    \item We propose \blip, a sound 
    abstraction-and-refinement framework 
    for certifying p-ROAs of stochastic 
    \ncss with nonsmooth controllers 
    through Bernstein-based local and
    outer generator verification. 

    \item We develop a QC-constrained 
    radial second-order verification 
    method that restores certified 
    state--remainder coupling lost during 
    controller-remainder lifting, 
    enabling local generator-decrease 
    certification without requiring 
    controller differentiability near the origin. 

    \item We introduce propagation-aware 
    Bernstein refinement that 
    selectively increases approximation 
    orders at influential activation 
    nodes, with direct-SMT fallback for unresolved cells. 

    \item Experiments on five stochastic 
    \ncs benchmarks demonstrate 
    certified p-ROA inner approximations, 
    lower verification costs than 
    Direct-SMT in completed whole-task 
    comparisons, and effective 
    propagation-aware refinement. 
\end{itemize}

\section{Related Work}\label{sec:related}

\paragraph{Neural Certificates for Stochastic Systems.}
Lechner et al.~\cite{lechner2022stability} use neural supermartingales to
certify almost-sure asymptotic stability of discrete-time stochastic
systems. Badings et al.~\cite{badings2025policy} verify reach-avoid
properties using logarithmic neural certificates, while Neustroev et
al.~\cite{neustroev2025neural} develop continuous-time neural
supermartingale certificates for probabilistic reachability, avoidance,
and persistence. Unlike these specifications, p-ROA certification seeks
to identify initial states whose trajectories converge to an equilibrium
with at least a prescribed probability.

\paragraph{Neural-Network Quadratic Constraints.}
Fazlyab et al.~\cite{fazlyab2019efficient} exploit activation quadratic
constraints for neural-network Lipschitz certification. Yin et
al.~\cite{yin2022stability} employ quadratic and integral quadratic
constraints for stability and ROA analysis, while Hashemi et
al.~\cite{hashemi2021certifying} certify incremental QCs via convex
optimization. In contrast, \blip uses network-derived incremental QCs to
capture state--remainder dependencies within the smooth Bernstein-lifted
formulation, enabling radial second-order generator verification.

\paragraph{Lyapunov-Based p-ROA Estimation.}
SOS/SDP methods enforce polynomial Lyapunov inequalities through 
semidefinite optimization. Hafstein et al.~\cite{hafstein2018lyapunov} 
employ SOS programming to certify stability of linear stochastic 
differential equations, while Giesl et al.~\cite{giesl2025piecewise} 
construct piecewise-quadratic Lyapunov functions for nonlinear stochastic 
systems using linear programming. Such methods rely on prescribed 
certificate representations, which may restrict the resulting 
p-ROA estimates. PINN-based approaches instead learn neural
approximations of Zubov solutions: Liu et al.~\cite{liu2025physics} and
LyZNet~\cite{liu2024lyznet} obtain formally verified ROA estimates for
deterministic systems, while Su et al.~\cite{su2025verifying} extend this
approach to stochastic systems, deriving the certified 
\proa inner approximation. Their local second-order verification assumes smooth
closed-loop coefficients, whereas \blip handles nonsmooth controllers
through remainder lifting.

\section{Preliminaries}\label{sec:pre}

\subsection{Stochastic Neural Control Systems}
\label{subsec:sncs}

On a filtered probability space 
\((\Omega,\mathcal F,\{\mathcal F_t\}_{t\ge t_0},\mathbb P)\) 
satisfying the usual conditions, let \(B_t\) be an adapted 
\(d\)-dimensional standard Brownian motion. 

\begin{definition}[Stochastic neural control system]
\label{def:sncs}
A continuous-time stochastic neural control system (\ncs) is a tuple 
\[
\mathcal M
=
(\mathcal X,\mathcal D,\mathcal U,\pi,f,\sigma), 
\] 
where \(\mathcal X\subseteq\mathbb R^n\) is the state space, 
\(\mathcal D\subseteq\mathcal X\) 
is an open verification domain 
containing the origin and serving 
as the set of admissible
initial states for verification, \(\mathcal U\subseteq\mathbb R^m\) is the control 
input space, \(\pi:\mathcal X\to\mathcal U\) 
is a neural-network controller, 
\(
f:\mathcal X\times\mathcal U\to\mathbb R^n
\,\text{and}\,
\sigma:\mathcal X\times\mathcal U\to\mathbb R^{n\times d}
\) 
are the drift and diffusion maps, respectively. 
\end{definition}

For each \(\myvec{x}_0\in\mathcal X\), the closed-loop process
\(\myvec{x}_t(\myvec{x}_0)\) is governed by the
stochastic differential equation (SDE) 
\begin{equation}
\label{eq:sde}
\left\{
\begin{aligned}
d\myvec{x}_t
&=
f\bigl(\myvec{x}_t,\pi(\myvec{x}_t)\bigr)\,dt
+
\sigma\bigl(\myvec{x}_t,\pi(\myvec{x}_t)\bigr)\,dB_t,
\, t\ge t_0,
\\
\myvec{x}_{t_0}
&=
\myvec{x}_0.
\end{aligned}
\right.
\end{equation}
When the initial state is clear, we abbreviate 
\(\myvec{x}_t(\myvec{x}_0)\) as \(\myvec{x}_t\). 

\begin{assumption}
\label{ass:origin}
The plant maps $f,\sigma$ are $C^2$ in $(\myvec{x},u)$
and admit expressions built from polynomial and elementary 
operations (e.g., $\sin$, $\cos$, $\exp$, and division) 
with validated TM extensions~\cite{makino2003taylor}. 
These operations are well-defined on neighborhoods of all bounded 
state--input verification domains, including inputs enlarged by 
controller remainders. 
The controller $\pi$ is a finite feedforward network with 
affine layers and elementwise hidden activations $\phi_\ell$ 
satisfying $\frac{\phi_\ell(a)-\phi_\ell(b)}{a-b}
\in [\underline{\lambda}_\ell,\overline{\lambda}_\ell]$, 
$a\ne b$. 
For every $\myvec{x}_0\in\mathcal X$, 
\eqref{eq:sde} admits a unique 
global $\mathcal X$-valued 
strong solution \cite{mao2007stochastic}. 
Moreover, the origin is 
a closed-loop equilibrium: 
$\pi(0)=0$, $f(0,0)=0$, and $\sigma(0,0)=0$. 
\end{assumption}

\begin{definition}[Infinitesimal generator \cite{su2025verifying}]
\label{def:generator}
Let \(D\subseteq\mathcal X\) be open and 
\(V\in C^2(D;\mathbb R)\). The infinitesimal generator of 
\(\mathcal M\) applied to \(V\) is 
\[
\begin{aligned}
\mathcal L_{\mathcal M}V(\myvec{x})
=
\nabla V(\myvec{x})^\top
f\bigl(\myvec{x},\pi(\myvec{x})\bigr)+
\frac{1}{2}
\operatorname{Tr}
\left(
\sigma\bigl(\myvec{x},\pi(\myvec{x})\bigr)^\top
\nabla^2V(\myvec{x})
\sigma\bigl(\myvec{x},\pi(\myvec{x})\bigr)
\right).
\end{aligned}
\]
When \(\mathcal M\) is clear from context, we write 
\(\mathcal LV\).
\end{definition}

In particular, for 
\(
V_P(\myvec{x})
=
\myvec{x}^\top P\myvec{x},
\,
P=P^\top\succ0
\), 
and 
\(\sigma=[\sigma_1,\ldots,\sigma_d]\), we have 
\(
\mathcal LV_P(\myvec{x})
=
2\myvec{x}^\top
P f\bigl(\myvec{x},\pi(\myvec{x})\bigr)
+
\sum_{k=1}^{d}
\sigma_k\bigl(\myvec{x},\pi(\myvec{x})\bigr)^\top
P
\sigma_k\bigl(\myvec{x},\pi(\myvec{x})\bigr).
\)

\begin{definition}[Stochastic asymptotic stability \cite{mao2007stochastic}]
\label{def:sas}
The origin of \eqref{eq:sde} is stochastically asymptotically 
stable if the following conditions hold: 
\begin{enumerate}
    \item
    For every \(\varepsilon\in(0,1)\) and \(r>0\), there exists 
    \(\delta=\delta(\varepsilon,r)>0\) such that 
    \[
    \mathbb P
    \left\{
    \|\myvec{x}_t(\myvec{x}_0)\|_2<r,
    \ \forall t\ge t_0
    \right\}
    \ge 1-\varepsilon, \,
    whenever \, \|\myvec{x}_0\|_2<\delta. 
    \]

    \item
    For every \(\varepsilon\in(0,1)\), there exists 
    \(\delta_0=\delta_0(\varepsilon)>0\) such that 
    \[
      \mathbb P
      \allowbreak
      \left\{
      \allowbreak
      \lim_{t\to\infty}
      \allowbreak
      \|\myvec{x}_t(\myvec{x}_0)\|_2
      \allowbreak
      =0
      \allowbreak
      \right\}
      \ge 1-\varepsilon,\, 
      whenever \, \|\myvec{x}_0\|_2<\delta_0. 
    \] 
\end{enumerate}
\end{definition}

\begin{theorem}[Stochastic Lyapunov certificate]
\label{the:sas}
Let \(D\subseteq\mathcal X\) be an open neighborhood of the 
origin. If there exists a function 
\(V\in C^2(D;\mathbb R_{\ge0})\) which 
is positive definite and satisfies the generator-decrease condition
\[
\mathcal LV(\myvec{x})<0,
\,
\forall\myvec{x}\in D\setminus\{0\},
\]
then the origin of \eqref{eq:sde} is stochastically 
asymptotically stable. 
\end{theorem}

\subsection{Probabilistic Region of Attraction}
\label{subsec:proa}

\begin{definition}[Sublevel set]
\label{def:sublevel}
For a function \(V:\mathcal X\to\mathbb R\) and
\(c\in\mathbb R\), its sublevel-\(c\) set is
\(
V^c
:=
\left\{
\myvec{x}\in\mathcal X
\;\middle|\;
V(\myvec{x})\le c
\right\}.
\)
\end{definition} 
For an initial state \(\myvec{x}_0\in\mathcal X\), we define its
attraction probability by 
\(
\alpha_{\mathcal M}(\myvec{x}_0)
:=
\mathbb P
\left\{
\lim_{t\to\infty}
\myvec{x}_t(\myvec{x}_0)
=
0
\right\}
\). 
\begin{definition}[Probabilistic region of attraction (\proa)~\cite{camilli2000characterization}]
\label{def:proa}
For a prescribed probability level \(p\in[0,1]\), the
probabilistic region of attraction of \(\mathcal M\) is
\[
\mathcal R_p(\mathcal M)
:=
\left\{
\myvec{x}_0\in\mathcal X
\;\middle|\;
\alpha_{\mathcal M}(\myvec{x}_0)\ge p
\right\}.
\]
\end{definition}

\begin{definition}[\proa verification problem]
\label{def:proa-verification}
Given a stochastic \ncs \(\mathcal M\), a candidate set 
\(C\subseteq\mathcal D\), and a probability level 
\(p\in[0,1]\), \proa verification checks whether the following predicate holds 
\begin{equation*}
\mathsf{Verify}_p(\mathcal M,C)
:\Longleftrightarrow
\forall\myvec{x}_0\in C,
\,
\alpha_{\mathcal M}(\myvec{x}_0)\ge p.
\end{equation*}
Equivalently, the objective is to prove 
\(
C\subseteq\mathcal R_p(\mathcal M)
\).
\end{definition}

By Theorem~\ref{the:sas}, local generator decrease yields 
\(V_P^c\subseteq\mathcal R_p(\mathcal M)\) 
for every \(p\in(0,1)\) and sufficiently small \(c>0\). 

\subsection{PINN-Based \proa Composition}
\label{sec:pinn}

A stochastic Zubov function \(W\) satisfies 
an equation of the form 
\begin{equation}
\label{eq:stochastic-zubov}
\mathcal LW(\myvec{x})
=
-g(\myvec{x})\bigl(1-W(\myvec{x})\bigr),
\,
W(0)=0,
\end{equation}
where \(g\) is positive definite. 
Under standard hypotheses, the 
strict sublevel set \(\{\myvec{x}\mid W(\myvec{x})<1\}\) 
characterizes the states having 
positive attraction probability 
\cite{camilli2000characterization,su2025verifying}. 

Following~\cite{su2025verifying}, let
\(W_{\mathrm{PINN}}:\mathcal X\to\mathbb R\) be a PINN that approximates a
solution of~\eqref{eq:stochastic-zubov}. Its restriction to the
verification domain satisfies
\(W_{\mathrm{PINN}}|_{\mathcal D}\in C^2(\mathcal D;\mathbb R_{\ge0})\)
and \(W_{\mathrm{PINN}}(0)=0\). 
The PINN-based \proa construction of \cite{su2025verifying}
combines a local quadratic function
\(
V_P(\myvec{x})=\myvec{x}^\top P\myvec{x}
\),
where \(P=P^\top\succ0\), with the outer neural candidate
\(W_{\mathrm{PINN}}\). 
Its verification interface consists of
\begin{align}
\mathcal LV_P(\myvec{x})
&<0,
&
\forall\myvec{x}
&\in
V_P^{c_2}\setminus\{0\},
\label{eq:local-verification-objective}
\\
\mathcal LW_{\mathrm{PINN}}(\myvec{x})
&\le-\zeta,
&
\forall\myvec{x}
&\in
W_{\mathrm{PINN}}^{\beta_2}
\setminus
W_{\mathrm{PINN}}^{\beta_1},
\label{eq:outer-verification-objective}
\\
W_{\mathrm{PINN}}^{\beta_1}
&\subseteq
V_P^{c_1}
\subseteq
V_P^{c_2}
\subseteq
W_{\mathrm{PINN}}^{\beta_2}
\subseteq\mathcal D,
\label{eq:patching-objective}
\end{align}
where
\(
0<c_1<c_2
\),
\(
0<\beta_1<\beta_2
\), and
\(
\zeta>0
\).
All sublevel sets are taken over \(\mathcal X\). 
Define the lower bound from~\cite[Proposition~15]{su2025verifying}
\begin{equation}
\label{eq:blip-attraction-lower-bound}
\begin{gathered}
\underline{\alpha}_{P,W_{\mathrm{PINN}}}(\myvec{x})
:=\\
\begin{cases}
\displaystyle
1-\frac{V_P(\myvec{x})}{c_2},
& W_{\mathrm{PINN}}(\myvec{x})<\beta_1,
\\[3mm]
\displaystyle
\max\left\{
1-\frac{V_P(\myvec{x})}{c_2},
\left(1-\frac{c_1}{c_2}\right)
\left(1-\frac{W_{\mathrm{PINN}}(\myvec{x})}{\beta_2}\right)
\right\},
& W_{\mathrm{PINN}}(\myvec{x})\in[\beta_1,\beta_2],
\\[3mm]
0,
& W_{\mathrm{PINN}}(\myvec{x})>\beta_2.
\end{cases}
\end{gathered}
\end{equation}

\begin{theorem}[PINN-based \proa composition~\cite{su2025verifying}]
\label{thm:pinn-composition}
Let \(P=P^\top\succ0\) and \(W_{\mathrm{PINN}}:\mathcal X\to\mathbb R\), with
\(W_{\mathrm{PINN}}|_{\mathcal D}\in C^2(\mathcal D;\mathbb R_{\ge0})\) on the
open verification domain \(\mathcal D\) containing the origin. If 
\eqref{eq:local-verification-objective}--
\eqref{eq:patching-objective} hold, including the containment 
\(W_{\mathrm{PINN}}^{\beta_2}\subseteq\mathcal D\) required by 
\cite[Theorem~14]{su2025verifying}, then 
\(
\underline{\alpha}_{P,W_{\mathrm{PINN}}}(\myvec{x})
\le\alpha_{\mathcal M}(\myvec{x})
\)
for all \(\myvec{x}\in\mathcal D\). Consequently, for every
\(p\in[0,1]\),
\(
\left\{\myvec{x}\in\mathcal D\mid
\underline{\alpha}_{P,W_{\mathrm{PINN}}}(\myvec{x})\ge p\right\}
\subseteq\mathcal R_p(\mathcal M)
\). 
\end{theorem}

\subsection{Polynomial Abstractions}
\label{sec:polynomial}

\begin{definition}[Taylor model (TM)~\cite{berz1998verified}]
\label{def:polynomial-abstraction}
Let \(D\subseteq\mathbb R^n\) be a bounded domain and 
\(h:D\to\mathbb R^q\). An order-\(k\) Taylor model (TM) of 
\(h\) on \(D\) is a pair 
\(
\mathcal T_k[h]=(p,I)
\), 
where \(p:\mathbb R^n\to\mathbb R^q\) is a polynomial of 
degree at most \(k\), and \(I\subseteq\mathbb R^q\) is an 
interval remainder satisfying 
$h(\myvec{x})\in p(\myvec{x})+I,\,\forall\myvec{x}\in D$.
\end{definition}

The polynomial part preserves input--output dependence, 
while the interval remainder encloses approximation error
\cite{huang2022polar,wang2023polar}. 
For a continuous activation 
\(\varphi:[a,b]\to\mathbb R\), its 
order-\(N\) Bernstein polynomial is 
\begin{equation*} 
B_N[\varphi](s)=
\sum_{i=0}^{N}
\varphi\left(a+\frac{i}{N}(b-a)\right)
\binom{N}{i}
\left(\frac{s-a}{b-a}\right)^i
\left(\frac{b-s}{b-a}\right)^{N-i}.
\end{equation*}
Following POLAR~\cite{huang2022polar}, for 
\(J\) equispaced sample midpoints
\(z_r=a+(r-\frac12)\Delta s\), where \(\Delta s=(b-a)/J\),
the remainder radius is
\(
\varepsilon_{\varphi}
:=
\max_{r=1,\ldots,J}
\left|B_N[\varphi](z_r)-\varphi(z_r)\right|
+L_{\varphi}\Delta s
\), 
where \(L_{\varphi}\) is a
Lipschitz constant on \([a,b]\). The
corresponding TM is 
\(
\mathcal T_N[\varphi]=(B_N[\varphi],I_{\varphi})
\), where
\(
I_{\varphi}:=[-\varepsilon_{\varphi},\varepsilon_{\varphi}]
\), and hence 
\(
\varphi(s)\in B_N[\varphi](s)+I_{\varphi}
\) for all \(s\in[a,b]\). 
This construction
avoids differentiability requirements and 
accommodates nonsmooth Lipschitz activations. 
For \(a<0<b\), let \(B_N(s)=B_N[\relu](s)\). Exploiting
convexity, the tighter, sampling-free POLAR-Express abstraction
\cite{wang2023polar} is 
\begin{equation*}
\relu(s)
\in
\left(
B_N(s)-\frac{B_N(0)}{2}
\right)
+
\left[
-\frac{B_N(0)}{2},
\frac{B_N(0)}{2}
\right],
\,
s\in[a,b].
\end{equation*}
If \(a\ge0\) or \(b\le0\), \relu is represented exactly.

Layerwise TM propagation yields 
\(
\pi(\myvec{x})
=
p_\pi(\myvec{x})+e_\pi(\myvec{x})
\), 
where \(p_\pi\) is the propagated polynomial part and
\(e_\pi(\myvec{x})\in\mathcal E_\pi,
\,
\forall\myvec{x}\in D\), with
certified remainder box \(\mathcal E_\pi\). More
generally, we allow a state-dependent enclosure:
\begin{equation}
\label{eq:controller-remainder-map}
e_\pi(\myvec{x})\in\Delta_\pi(\myvec{x}),
\,
\forall\myvec{x}\in D,
\end{equation}
where the standard TM remainder is recovered by
\(\Delta_\pi(\myvec{x})\equiv\mathcal E_\pi\).

In Section~\ref{subsec:local-certificate}, \blip lifts the
remainder value to a fresh verification variable
\(\delta\in\Delta_\pi(\myvec{x})\). Since
\(e_\pi(\myvec{x})\) satisfies
\eqref{eq:controller-remainder-map}, universal verification over
\((\myvec{x},\delta)\) soundly covers the original controller
obtained by setting \(\delta=e_\pi(\myvec{x})\).

\section{BLIP: Bernstein-Lifted Iterative \proa Verification}\label{sec:blip}

\subsection{Overview of BLIP}\label{sec:overview}

\begin{figure}[htbp]
    \centering
    \includegraphics[width=0.7\linewidth]{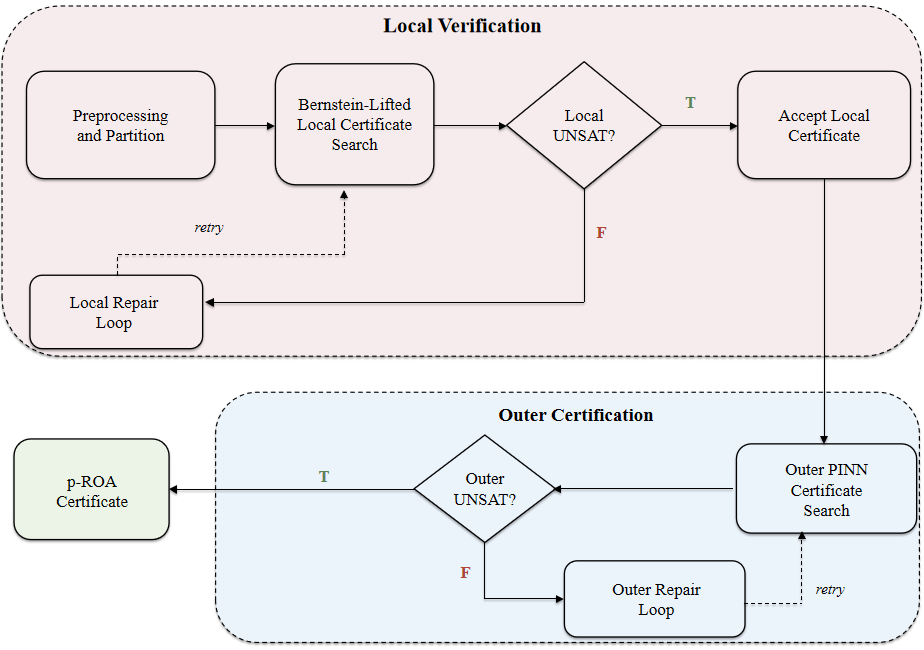}
    \caption{Overview of the \blip abstraction-and-refinement framework.} 
    \Description{Flowchart with a local verification loop followed by an outer certification loop. Each loop retries after a failed check, and successful outer verification produces a p-ROA certificate.}
    \label{fig:blip-workflow}
\end{figure}

Fig.~\ref{fig:blip-workflow} summarizes the local and outer verification
stages of \blip. Local verification 
sequentially applies Bernstein-based generator 
upper bounds, QC-constrained radial verification, 
selective refinement, and Direct-SMT fallback, 
with local-level reduction when needed. 
The outer stage verifies generator decrease 
and level-set containments, using 
binary search to adjust outer levels. 

\subsection{Bernstein-Lifted Local Certificate Search}\label{subsec:local-certificate}
To establish~\eqref{eq:local-verification-objective}, 
\blip partitions an axis-aligned cover of 
\(V_P^{c_2}\) and retains cells \(D_j\) with 
\(D_j\cap V_P^{c_2}\ne\emptyset\). 
Controller enclosures cover whole cells, while SMT 
queries retain the sublevel constraint. 

\begin{lemma}[Soundness of partitioned local verification]
\label{lem:partition-soundness}
Let \(D_1,\ldots,D_{N_{\mathrm{cell}}}\subseteq\mathcal X\) be the retained cells of
an axis-aligned box partition covering \(V_P^{c_2}\).
If \(\mathcal L_{\mathcal M}V_P<0\) on
\((D_j\cap V_P^{c_2})\setminus\{0\}\) for every \(j=1,\ldots,N_{\mathrm{cell}}\),
then \(\mathcal L_{\mathcal M}V_P<0\) on \(V_P^{c_2}\setminus\{0\}\).
\end{lemma}

\begin{proof}
Every \(\myvec{x}\in V_P^{c_2}\setminus\{0\}\) 
belongs to a retained 
cell \(D_j\), so the corresponding 
subtask gives the result. 
\end{proof}

\paragraph{Cellwise Generator Upper Bound.}
Let \((p_j,E_j^{\mathrm{raw}})\) be a controller TM on \(D_j\)
as in Section~\ref{sec:polynomial}, where \(E_j^{\mathrm{raw}}\)
is a certified remainder box centered at zero satisfying
\(\pi(\myvec{x})-p_j(\myvec{x})\in E_j^{\mathrm{raw}}\)
for all \(\myvec{x}\in D_j\).
We normalize \(p_{\pi,j}(0)=0\) by setting 
\(
p_{\pi,j}=p_j-p_j(0)\),
\(E_j=E_j^{\mathrm{raw}}
+[-|p_j(0)|,|p_j(0)|]\).
The resulting enclosure is certified with \(0\in E_j\) 
and is used throughout the local certificate search. 
For a candidate \(W\) that is \(C^2\) 
on a neighborhood of \(D_j\), 
define the open-loop generator expression 
\begin{equation*}
G_W(\myvec{x},u)
:=
\nabla W(\myvec{x})^\top f(\myvec{x},u)
+\frac{1}{2}\operatorname{Tr}\!\left(
\sigma(\myvec{x},u)^\top
\nabla^2W(\myvec{x})
\sigma(\myvec{x},u)
\right).
\end{equation*}
Using validated TM composition~\cite{makino2003taylor}, 
BLIP combines enclosures of \(f\), \(\sigma\), 
\(\nabla W\), and \(\nabla^2W\) to obtain a scalar TM 
\((p_{\mathcal L,j},I_{\mathcal L,j})\) for 
\(G_W(\myvec{x},p_{\pi,j}(\myvec{x})+E_j)\). 
Each operation preserves inclusion over \(D_j\times E_j\). The upper
endpoint of the remainder interval gives the pointwise generator upper bound 
\begin{equation}
\label{eq:generator-envelope}
\overline{\mathcal L}_{W,j}(\myvec{x})
:=p_{\mathcal L,j}(\myvec{x})+\sup I_{\mathcal L,j},
\qquad \myvec{x}\in D_j.
\end{equation}

\begin{lemma}[Soundness of the generator upper bound]
\label{lem:generator-upper-bound}
Suppose \(\pi(\myvec{x})\in p_{\pi,j}(\myvec{x})+E_j\)
on \(D_j\), and the scalar TM satisfies 
\(
G_W\!\left(\myvec{x},p_{\pi,j}(\myvec{x})+\delta\right)
\in p_{\mathcal L,j}(\myvec{x})+I_{\mathcal L,j}
\) 
for all \((\myvec{x},\delta)\in D_j\times E_j\).
Then 
\[
\mathcal L_{\mathcal M}W(\myvec{x})
\le\overline{\mathcal L}_{W,j}(\myvec{x}),
\qquad \forall\myvec{x}\in D_j.
\]
\end{lemma}

\begin{proof}
Substituting \(\delta=\pi(\myvec{x})-p_{\pi,j}(\myvec{x})\in E_j\)
into the TM enclosure and taking the upper endpoint of
\(I_{\mathcal L,j}\) gives the claimed inequality. 
\end{proof}

Bernstein coefficient bounds give a certified scalar bound
\(U_j\ge\sup_{\myvec{x}\in D_j}\overline{\mathcal L}_{V_P,j}(\myvec{x})\).
A cell is discharged if \(U_j<0\). Since \(\mathcal L_{\mathcal M}V_P(0)=0\), 
this check cannot certify cells containing the origin. 
As the generator has no constant or linear term 
at the equilibrium, we exploit its second-order 
behavior~\cite{su2025verifying} to establish 
a quadratic decrease margin 
\(-\varepsilon_j\|\myvec{x}\|_2^2\). 
Since the closed-loop generator need not be \(C^2\), 
we construct a smooth lifted generator in the following. 

\paragraph{Lifted-Generator Abstraction.}
Write the controller remainder explicitly as 
\begin{equation}
\label{eq:blip-controller-decomposition}
\pi(\myvec{x})
=
p_{\pi,j}(\myvec{x})+e_{\pi,j}(\myvec{x}),
\,
e_{\pi,j}(\myvec{x})\in\Delta_{\pi,j}(\myvec{x}),
\quad
\forall\myvec{x}\in D_j.
\end{equation}
Here \(E_j\) is the normalized remainder box defined above, with
\(\Delta_{\pi,j}(\myvec{x})\subseteq E_j\).
We then lift the controller remainder to an independent 
variable $\delta\in\mathbb R^m$ and define 
the lifted drift, diffusion, and generator by 
\begin{align*}
\widehat f_j(\myvec{x},\delta)
&:=f\bigl(\myvec{x},p_{\pi,j}(\myvec{x})+\delta\bigr),\quad
\widehat\sigma_{k,j}(\myvec{x},\delta)
:=\sigma_k\bigl(\myvec{x},p_{\pi,j}(\myvec{x})+\delta\bigr),
\quad k=1,\ldots,d,\\
H_{P,j}(\myvec{x},\delta)
&:=2\myvec{x}^{\top}P\widehat f_j(\myvec{x},\delta)
+\sum_{k=1}^{d}\widehat\sigma_{k,j}(\myvec{x},\delta)^{\top}
P\widehat\sigma_{k,j}(\myvec{x},\delta).
\end{align*}

By~\eqref{eq:blip-controller-decomposition}, 
\(\mathcal L_{\mathcal M}V_P(\myvec{x}) 
=H_{P,j}(\myvec{x},e_{\pi,j}(\myvec{x}))\) on \(D_j\). 
The lifted generator is \(C^2\) 
in \((\myvec{x},\delta)\), so its 
derivatives do not require 
differentiating the original controller. 

\paragraph{Lifted Second-Order Condition.}
The equilibrium identities and \(p_{\pi,j}(0)=0\) imply 
\(H_{P,j}(0,0)=0\) and \(D_{(\myvec{x},\delta)}H_{P,j}(0,0)=0\). 
For \(h_{P,j}(\myvec{x}):=H_{P,j}(\myvec{x},0)\), set 
\(A_j:=D_{\myvec{x}}\widehat f_j(0,0)\) and 
\(\Sigma_{k,j}:=D_{\myvec{x}}\widehat\sigma_{k,j}(0,0)\).
The equilibrium identities and \(C^2\) regularity yield, as \(\myvec{x}\to0\), 
\(
\widehat f_j(\myvec{x},0)=A_j\myvec{x}+O(\|\myvec{x}\|_2^2)\),
\(\widehat\sigma_{k,j}(\myvec{x},0)
=\Sigma_{k,j}\myvec{x}+O(\|\myvec{x}\|_2^2)
\). 
Substituting these first-order 
expansions into \(h_{P,j}\) gives 
the nominal quadratic form 
\(-\myvec{x}^{\top}Q_j\myvec{x}\), where 
\begin{equation}
\label{eq:blip-Q-definition}
Q_j
:=
-
\left(
PA_j+A_j^\top P
+
\sum_{k=1}^{d}\Sigma_{k,j}^\top P \Sigma_{k,j}
\right).
\end{equation}
Thus
\(h_{P,j}(\myvec{x})
=-\myvec{x}^{\top}Q_j\myvec{x}
+o(\|\myvec{x}\|_2^2)\) and
\(D_{\myvec{x}}^2h_{P,j}(0)=-2Q_j\).
With \(\myvec{z}:=[\myvec{x}^{\top},\delta^{\top}]^{\top}\) and
\(\overline Q_j:=\operatorname{diag}(Q_j,0)\), the nominal quadratic form
has joint Hessian
\(D_{(\myvec{x},\delta)}^2(-\myvec{x}^{\top}Q_j\myvec{x})=-2\overline Q_j\).
Subtracting this nominal Hessian from the joint Hessian of \(H_{P,j}\)
gives the joint Hessian residual 
\begin{equation}
\label{eq:blip-joint-residual}
M_{P,j}(\myvec{x},\delta)
:=
D_{(\myvec{x},\delta)}^2H_{P,j}(\myvec{x},\delta)
+
2\overline Q_j.
\end{equation}
For \(\varepsilon_j>0\), the radial second-order 
verification target is 
\begin{equation}
\label{eq:blip-radial-residual-condition}
\myvec{z}^{\top}M_{P,j}(\myvec{x},\delta)\myvec{z}
\le 2\myvec{x}^{\top}(Q_j-\varepsilon_j I_n)\myvec{x}.
\end{equation}
On a radially closed joint domain containing 
the state--remainder pairs 
\((\myvec{x},e_{\pi,j}(\myvec{x}))\), 
this condition for \(\myvec{x}\ne0\) 
implies \(\mathcal L_{\mathcal M}V_P(\myvec{x}) 
\le-\varepsilon_j\|\myvec{x}\|_2^2\) 
by Taylor's integral formula, 
as shown in Proposition~\ref{prop:blip-local-certificate}. 

\paragraph{Network-Derived Incremental QCs.}
However, the independent remainder box \(E_j\) admits spurious 
state--remainder pairs with nonvanishing \(\delta\) 
as \(\myvec{x}\to0\), potentially preventing 
verification of~\eqref{eq:blip-radial-residual-condition}. 
To constrain this dependency, 
BLIP derives homogeneous incremental QCs 
for \(e_{\pi,j}=\pi-p_{\pi,j}\) from 
network increments~\cite{fazlyab2019efficient,hashemi2021certifying}, 
preserving radial closure with one quadratic 
constraint per output and no hidden-layer variables. 

Let \(L\) be the number of affine 
layers in \(\pi\), with weight matrices 
\(W_\ell\) and bias vectors \(b_\ell\), \(\ell=1,\ldots,L\). 
Using the activations \(\phi_\ell\) 
from Assumption~\ref{ass:origin}, 
write \(h_0(\myvec{x})=\myvec{x}\) for the network input and
\(\pi(\myvec{x})=W_Lh_{L-1}(\myvec{x})+b_L\) for the output.
For hidden layers \(\ell=1,\ldots,L-1\), the preactivation and output
vectors are \(a_\ell(\myvec{x})=W_\ell h_{\ell-1}(\myvec{x})+b_\ell\) and
\(h_\ell(\myvec{x})=\phi_\ell(a_\ell(\myvec{x}))\), respectively. 
Let \(\Delta h_\ell(\myvec{x})=h_\ell(\myvec{x})-h_\ell(0)\),
\(\ell=0,\ldots,L-1\), denote the output 
increment relative to the origin. 
By the bounded incremental slope condition 
in Assumption~\ref{ass:origin}, 
there exists a diagonal matrix 
\(\Theta_\ell(\myvec{x})\) with diagonal entries in 
\([\underline\lambda_\ell,\overline\lambda_\ell]\) 
satisfying the layer increment identity below. 
Using \(\pi(0)=0\), the resulting exact identities define 
the controller's incremental 
coefficient matrix \(K_\pi(\myvec{x})\): 
\[
\begin{aligned}
\Delta h_\ell(\myvec{x})&=\Theta_\ell(\myvec{x})W_\ell\Delta h_{\ell-1}(\myvec{x}),
\qquad \pi(\myvec{x})=K_\pi(\myvec{x})\myvec{x},\\
K_\pi(\myvec{x})
&=W_L\Theta_{L-1}(\myvec{x})W_{L-1}\cdots\Theta_1(\myvec{x})W_1.
\end{aligned}
\]
Biases cancel in preactivation differences but affect the activation
secant slopes. For ReLU, take
\([\underline\lambda_\ell,\overline\lambda_\ell]=[0,1]\).
These slope bounds remain valid across activation breakpoints;
no controller Jacobian is needed. 
Since \(p_{\pi,j}(0)=0\), define the incremental coefficient matrices
\(Y_{p,j}\) of \(p_{\pi,j}\) and \(T_{\pi,j}\) of \(e_{\pi,j}\) by
\[
\begin{aligned}
Y_{p,j}(\myvec{x})&:=\int_0^1 Dp_{\pi,j}(t\myvec{x})\,dt,&
p_{\pi,j}(\myvec{x})&=Y_{p,j}(\myvec{x})\myvec{x},\\
T_{\pi,j}(\myvec{x})&:=K_\pi(\myvec{x})-Y_{p,j}(\myvec{x}),&
e_{\pi,j}(\myvec{x})&=T_{\pi,j}(\myvec{x})\myvec{x}.
\end{aligned}
\]

All matrix bounds below are componentwise.
Let \([\Theta_\ell]\) be the interval matrix with diagonal entries
\([\underline\lambda_\ell,\overline\lambda_\ell]\).
Interval matrix multiplication gives
\(
[\underline K_{\pi,j},\overline K_{\pi,j}]
:=W_L[\Theta_{L-1}]W_{L-1}\cdots[\Theta_1]W_1
\),
which encloses \(K_\pi(\myvec{x})\) on \(D_j\). 
We compute \(Y_{p,j}\) termwise from \(p_{\pi,j}\).
Bernstein coefficient bounds, including roundoff, certify
\(\underline Y_{p,j}\le Y_{p,j}(\myvec{x})\le\overline Y_{p,j}\)
for all \(\myvec{x}\in D_j\). 
Since \(T_{\pi,j}=K_\pi-Y_{p,j}\), set 
\(
\underline T_{\pi,j}:=\underline K_{\pi,j}-\overline Y_{p,j}\), 
\(
\overline T_{\pi,j}:=\overline K_{\pi,j}-\underline Y_{p,j}
\). 
Then 
\(\underline T_{\pi,j}\le T_{\pi,j}(\myvec{x})\le\overline T_{\pi,j}\)
for every \(\myvec{x}\in D_j\). 

For each output \(i=1,\ldots,m\) and 
state coordinate \(k=1,\ldots,n\), 
define the interval center and radius by 
\(
\mu_{j,i,k}:=
\frac{(\underline T_{\pi,j})_{ik}+(\overline T_{\pi,j})_{ik}}{2}\), 
\(
r_{j,i,k}:=
\frac{(\overline T_{\pi,j})_{ik}-(\underline T_{\pi,j})_{ik}}{2}
\). 
Write \(\mu_{j,i}=(\mu_{j,i,1},\ldots,\mu_{j,i,n})^\top\) and 
\(r_{j,i}=(r_{j,i,1},\ldots,r_{j,i,n})^\top\). 
Using \(e_{\pi,j}(\myvec{x})=T_{\pi,j}(\myvec{x})\myvec{x}\), 
the triangle and Cauchy--Schwarz 
inequalities~\cite{steele2004cauchy} yield 
\[
|e_{\pi,j,i}(\myvec{x})-\mu_{j,i}^{\top}\myvec{x}|
=\left|\sum_{k=1}^{n}
\bigl((T_{\pi,j}(\myvec{x}))_{ik}-
\mu_{j,i,k}\bigr)x_k\right|\le\sum_{k=1}^{n}r_{j,i,k}|x_k|
\le\|r_{j,i}\|_2\|\myvec{x}\|_2.
\] 
Define the quadratic polynomials 
\(
q_{j,i}(\myvec{x},\delta)
:=\|r_{j,i}\|_2^2\myvec{x}^{\top}\myvec{x}
-(\delta_i-\mu_{j,i}^{\top}\myvec{x})^2\),\( i=1,\ldots,m\).

Squaring the preceding bound shows that
\(q_{j,i}(\myvec{x},e_{\pi,j}(\myvec{x}))\ge0\) on \(D_j\). 
Hence, imposing \(q_{j,i}(\myvec{x},\delta)\ge0\) 
on the lifted variables 
retains every true state--remainder pair. 
These constraints imply \(\myvec{x}=0\Rightarrow\delta=0\) and 
\(|\delta_i|\le(\|\mu_{j,i}\|_2+\|r_{j,i}\|_2)\|\myvec{x}\|_2\), 
restoring the remainder's vanishing scale near the equilibrium. 
These QCs retain directional state--remainder dependence through the 
centered terms \(\delta_i-\mu_{j,i}^{\top}\myvec{x}\), 
while preserving radial homogeneity. 

\paragraph{QC-Constrained Joint Domain.}
Let \(B_j\) be the smallest axis-aligned box containing \(D_j\) and the
origin. 
The radial second-order condition is verified on
\[
S_{c,j}^{\mathrm{QC}}
:=\{(\myvec{x},\delta):
\myvec{x}\in B_j\cap V_P^c,\ \delta\in E_j,\
q_{j,i}(\myvec{x},\delta)\ge0,\ i=1,\ldots,m\}.
\]
\begin{qclemma}[QC validity and radial closure]
Every \(\myvec{x}\in D_j\cap V_P^c\) satisfies
\((\myvec{x},e_{\pi,j}(\myvec{x}))\in S_{c,j}^{\mathrm{QC}}\).
If the full ambient-space ellipsoid satisfies 
\begin{equation}
\label{eq:blip-radial-domain}
\{\myvec{x}\in\mathbb R^n:\myvec{x}^{\top}P\myvec{x}\le c\}
\subseteq\mathcal D\subseteq\mathcal X,
\end{equation}

then \(S_{c,j}^{\mathrm{QC}}\) is radially closed. 
\end{qclemma}
\begin{proof} 
Endpoint inclusion follows from the certified 
remainder enclosure and QC validity. For any 
\((\myvec{x},\delta)\in S_{c,j}^{\mathrm{QC}}\) 
and \(t\in[0,1]\), we have \(tB_j\subseteq B_j\),
\(tE_j\subseteq E_j\), and
\((t\myvec{x})^\top P(t\myvec{x})\le c\).
By~\eqref{eq:blip-radial-domain}, \(t\myvec{x}\in\mathcal X\), hence
\(t\myvec{x}\in V_P^c\).
Also, \(q_{j,i}(t\myvec{x},t\delta)=t^2q_{j,i}(\myvec{x},\delta)\ge0\).
Thus \(S_{c,j}^{\mathrm{QC}}\) is radially closed. 
\end{proof}
The intermediate pairs \((t\myvec{x},t\delta)\) need not equal 
\((t\myvec{x},e_{\pi,j}(t\myvec{x}))\). The controller enclosure is 
required at the true endpoints in \(D_j\). 
The QCs restrict the joint verification domain, 
on which the radial 
second-order condition~\eqref{eq:blip-radial-residual-condition} 
is verified. 

\begin{proposition}[Cellwise Bernstein-lifted local certificate]
\label{prop:blip-local-certificate}
Let Assumption~\ref{ass:origin} hold, let 
\(P=P^\top\succ0\), \(c>0\), 
and let \(D_j\) be a retained cell. 
Suppose the containment~\eqref{eq:blip-radial-domain} holds, 
the interval enclosure of \(T_{\pi,j}\) 
is certified on \(D_j\) 
and \(H_{P,j}\) is \(C^2\) on an open neighborhood of 
\(S_{c,j}^{\mathrm{QC}}\).
Let \(Q_j\) be defined by~\eqref{eq:blip-Q-definition} and 
let \(\varepsilon_j>0\). 
If~\eqref{eq:blip-radial-residual-condition} holds for every
\((\myvec{x},\delta)\in S_{c,j}^{\mathrm{QC}}\) 
with \(\myvec{x}\ne0\), 
or equivalently, by~\eqref{eq:blip-joint-residual}, 
\begin{equation}
\label{eq:blip-radial-hessian-condition}
\myvec{z}^{\top}D_{(\myvec{x},\delta)}^2H_{P,j}(\myvec{x},\delta)\myvec{z}
\le-2\varepsilon_j\|\myvec{x}\|_2^2,
\end{equation}
then
\begin{equation}
\label{eq:blip-local-decrease}
\mathcal L_{\mathcal M}V_P(\myvec{x})
\le
-\varepsilon_j\|\myvec{x}\|_2^2
<0,
\,
\forall\myvec{x}\in
\bigl(D_j\cap V_P^c\bigr)\setminus\{0\}.
\end{equation}
\end{proposition}

\begin{proof}
Fix \((\myvec{x},\delta)\in S_{c,j}^{\mathrm{QC}}\) with \(\myvec{x}\ne0\)
and let \(\varphi(t)=H_{P,j}(t\myvec{x},t\delta)\). 
By radial closure and the assumed \(C^2\) regularity, 
Taylor's integral formula applies. Since 
\(\varphi(0)=\varphi'(0)=0\), it yields 
\(
H_{P,j}(\myvec{x},\delta)
=\int_0^1(1-t)\myvec{z}^{\top}
D_{(\myvec{x},\delta)}^2H_{P,j}(t\myvec{x},t\delta)\myvec{z}\,dt
\). By~\eqref{eq:blip-joint-residual}, this is
\begin{equation}
\label{eq:blip-taylor-decomposition}
H_{P,j}(\myvec{x},\delta)
=-\myvec{x}^{\top}Q_j\myvec{x}
+\int_0^1(1-t)\myvec{z}^{\top}
M_{P,j}(t\myvec{x},t\delta)\myvec{z}\,dt. 
\end{equation}
Radial closure permits~\eqref{eq:blip-radial-residual-condition}
to be applied at \((t\myvec{x},t\delta)\) for \(t>0\). 
Canceling \(t^2\) yields 
\(\myvec{z}^{\top}M_{P,j}(t\myvec{x},t\delta)\myvec{z} 
\le2\myvec{x}^{\top}(Q_j-\varepsilon_j I_n)\myvec{x}\). 
Substituting this bound into~\eqref{eq:blip-taylor-decomposition} 
gives
\[
\begin{aligned}
H_{P,j}(\myvec{x},\delta)
&\le-\myvec{x}^{\top}Q_j\myvec{x}
+2\myvec{x}^{\top}(Q_j-\varepsilon_j I_n)\myvec{x}
\int_0^1(1-t)\,dt\\
&=-\varepsilon_j\|\myvec{x}\|_2^2.
\end{aligned}
\]
The QC validity lemma makes \(\delta=e_{\pi,j}(\myvec{x})\) admissible 
for every \(\myvec{x}\in(D_j\cap V_P^c)\setminus\{0\}\). 
Substituting this value and using 
\(\mathcal L_{\mathcal M}V_P=H_{P,j}(\myvec{x},e_{\pi,j}(\myvec{x}))\) 
proves~\eqref{eq:blip-local-decrease}.
\end{proof}

\paragraph{SMT Query.}
The counterexample query checks both violation of the 
full-ellipsoid containment~\eqref{eq:blip-radial-domain} 
and violation of the radial second-order condition 
on the QC-constrained joint domain: 
\begin{equation}
\label{eq:blip-smt-query}
\begin{aligned}
&\Bigl(\exists\myvec{x}\in\mathbb R^n.\quad
\myvec{x}^{\top}P\myvec{x}\le c
\ \wedge\ \myvec{x}\notin\mathcal D\Bigr)\\
&\quad\lor\ \Bigl(\exists\myvec{x},\delta.\quad
(\myvec{x},\delta)\in S_{c,j}^{\mathrm{QC}}
\ \wedge\ \myvec{x}^{\top}\myvec{x}>0\;\wedge\;
\myvec{z}^{\top}D_{(\myvec{x},\delta)}^2H_{P,j}(\myvec{x},\delta)\myvec{z}
+2\varepsilon_j\myvec{x}^{\top}\myvec{x}>0\Bigr).
\end{aligned}
\end{equation}

The first disjunct ranges over \(\mathbb R^n\) 
to certify~\eqref{eq:blip-radial-domain}. 
An \textsc{unsat} result verifies the local 
decrease condition by 
Proposition~\ref{prop:blip-local-certificate}. 
Otherwise the cell remains unresolved and 
should be left for the repair loop. 
Once all cells are discharged, 
Lemma~\ref{lem:partition-soundness}
establishes~\eqref{eq:local-verification-objective}. 

To improve numerical scaling near the origin, we use 
\(\myvec{x}=r\myvec{v}\), \(\delta=r\myvec{d}\), \(r>0\), and 
\(\|\myvec{v}\|_1=1\) to cancel the common \(r^2\) factor in the 
Hessian inequality of~\eqref{eq:blip-smt-query}. Constraints are 
evaluated on \((r\myvec{v},r\myvec{d})\), with 
\(q_{j,i}(r\myvec{v},r\myvec{d})=r^2q_{j,i}(\myvec{v},\myvec{d})\). 
The normalized condition is equivalent for \(r>0\).
We also check its directional limit at \(r=0\).

\subsection{Local Repair Loop}\label{sec:local loop}

For a cell \(D_j\) that remains unresolved, 
\blip refines the 
cellwise lifted-generator abstraction while keeping 
\(P\) and \(c_2\) unchanged. 

\paragraph{Lifted-Generator Abstraction Refinement.}
Increasing Bernstein orders reduces approximation 
conservatism but raises verification costs. 
BLIP therefore prioritizes nodes by predicted 
remainder reduction, considering only those 
whose certified input intervals contain a 
nonsmooth breakpoint. Let 
\(\mathcal N_{\mathrm{ref},j}\) denote 
the set of all 
refinable activation nodes for \(D_j\). 
For each \(\nu\in\mathcal N_{\mathrm{ref},j}\), let 
\(
\mathcal E_{\nu,j}\subseteq[-\rho_{\nu,j},\rho_{\nu,j}]
\) 
be its local Bernstein 
remainder enclosure and let 
\(\widehat\rho_{\nu,j}\) be its 
predicted radius after the proposed 
order increase.
For ReLU, \(\widehat\rho_{\nu,j}\) is obtained by 
reevaluating the POLAR-Express remainder-radius formula in 
Section~\ref{sec:polynomial} at 
the proposed order on the node's 
fixed current input interval. 
Let \(\Gamma_{\nu,j}\) denote the 
nonnegative downstream output-influence 
vector. Since ReLU is \(1\)-Lipschitz, 
initialize the backward gain vector 
\(\myvec{g}_L=\mathbf{1}_m\) at the output and compute 
\(
\myvec{g}_{\ell-1}=|W_\ell|^\top\myvec{g}_\ell
\;(\ell=L,\ldots,2),
\;
\|\Gamma_{\nu,j}\|_1=(\myvec{g}_\ell)_k,
\;\nu=(\ell,k)
\). 
Here \(\nu=(\ell,k)\) identifies 
neuron \(k\) in hidden layer 
\(\ell\), absolute values are 
componentwise, and output scaling is 
absorbed into \(W_L\). 
The propagation-aware refinement score is 
\begin{equation}
\label{eq:local-refinement-score}
s_{\nu,j}
:=
\|\Gamma_{\nu,j}\|_1
\left[
\rho_{\nu,j}-\widehat\rho_{\nu,j}
\right]_+,
\,
[q]_+:=\max\{q,0\}.
\end{equation}
At each iteration, \(k\)-means clustering~\cite{macqueen1967some} 
groups refinable nodes by score~\eqref{eq:local-refinement-score}. 
BLIP increases the Bernstein orders of the 
highest-mean cluster, rebuilds the 
controller enclosure, generator upper bound, 
and incremental QCs, and reruns both local 
checks. This repeats until the cell is 
discharged or the refinement limit is reached. 

\paragraph{Direct-SMT Fallback.}
For each cell \(D_j\) still unresolved at the refinement limit,
\blip checks the original generator using 
\begin{equation}
\label{eq:local-direct-fallback}
\mathsf{Direct}(D_j,c_2)
:\Longleftrightarrow
\exists\myvec{x}.\,
\myvec{x}\in D_j
\;\wedge\;
0<
\myvec{x}^{\top}P\myvec{x}
\le c_2
\;\wedge\;
\mathcal L_{\mathcal M}V_P(\myvec{x})\ge0.
\end{equation}
If \(\mathsf{Direct}(D_j,c_2)\) 
is \textsc{unsat}, the decrease 
condition is verified on 
\((D_j\cap V_P^{c_2})\setminus\{0\}\).
Otherwise, \(c_2\) is reduced following 
the local level-set search 
in~\cite{su2025verifying}, 
and the local search is restarted. 

\subsection{Outer PINN Certificate Search}
\label{sec:outer search}
Since \(W_{\mathrm{PINN}}(0)=0\) and 
\(\beta_1>0\), continuity ensures that 
the outer verification region excludes 
an equilibrium neighborhood. 
The following counterexample constraints encode
\(W_{\mathrm{PINN}}^{\beta_1}\subseteq V_P^{c_1}\) and
\(V_P^{c_2}\subseteq W_{\mathrm{PINN}}^{\beta_2}\), respectively:
\begin{align}
&\exists\myvec{x}\in\mathcal X.\,
W_{\mathrm{PINN}}(\myvec{x})\le\beta_1
\wedge V_P(\myvec{x})>c_1,
\label{eq:outer-inner-query}\\
&\exists\myvec{x}\in\mathcal X.\,
V_P(\myvec{x})\le c_2
\wedge W_{\mathrm{PINN}}(\myvec{x})>\beta_2.
\label{eq:outer-containment-query}
\end{align}

Constraints \eqref{eq:outer-inner-query}
and \eqref{eq:outer-containment-query} verify 
the two nesting relations. BLIP additionally 
checks \(W_{\mathrm{PINN}}^{\beta_2}\subseteq\mathcal D\) 
through the unsatisfiability of 
\[
\exists \myvec{x}\in\mathcal X\setminus\mathcal D:
W_{\mathrm{PINN}}(\myvec{x})\le\beta_2.
\]
Let \(\{D_j^{\rm out}\}_j\) be an 
axis-aligned box partition covering 
\(\mathcal D\cap W_{\mathrm{PINN}}^{\beta_2}\). 
Once \(W_{\mathrm{PINN}}^{\beta_2}\subseteq\mathcal D\) is verified, 
these cells cover the entire 
outer verification region required by 
Theorem~\ref{thm:pinn-composition}. 
On each \(D_j^{\rm out}\), construct 
\(\overline{\mathcal L}_{W_{\mathrm{PINN}},j}\) 
by~\eqref{eq:generator-envelope} with \(W=W_{\mathrm{PINN}}\). 
The Bernstein-based counterexample constraint is
\begin{equation}
\label{eq:outer-smt-query}
\exists\myvec{x}.\quad
\myvec{x}\in D_j^{\rm out}
\wedge
\beta_1<W_{\mathrm{PINN}}(\myvec{x})\le\beta_2
\wedge
\overline{\mathcal L}_{W_{\mathrm{PINN}},j}(\myvec{x})>-\zeta.
\end{equation}
By Lemma~\ref{lem:generator-upper-bound}, \textsc{unsat}
verifies the required generator decrease on 
\(D_j^{\rm out}\cap
(W_{\mathrm{PINN}}^{\beta_2}\setminus W_{\mathrm{PINN}}^{\beta_1})\). 
For a cell not verified by~\eqref{eq:outer-smt-query}, the
Direct-SMT fallback checks the original generator:
\begin{equation}
\label{eq:outer-direct-fallback}
\exists\myvec{x}.\quad
\myvec{x}\in D_j^{\rm out}
\wedge
\beta_1<W_{\mathrm{PINN}}(\myvec{x})\le\beta_2
\wedge
\mathcal L_{\mathcal M}W_{\mathrm{PINN}}(\myvec{x})>-\zeta.
\end{equation}
A cell is discharged by an \textsc{unsat} 
result from either query. Verifying all outer 
cells establishes~\eqref{eq:outer-verification-objective}. 
Together with the containment checks, 
Theorem~\ref{thm:pinn-composition} yields the 
certified probability lower bound 
\(\underline{\alpha}_{\mathcal M}:=\underline{\alpha}_{P,W_{\mathrm{PINN}}}\)
in~\eqref{eq:blip-attraction-lower-bound}. 

\subsection{Outer Repair Loop}\label{sec:outer loop} 
Upon failure, BLIP uses binary search~\cite{su2025verifying} 
to adjust the outer levels and repeat the 
generator and containment checks of 
Section~\ref{sec:outer search}, including 
\(W_{\mathrm{PINN}}^{\beta_2}\subseteq\mathcal D\). 
The search terminates at verified levels 
or the prescribed tolerance, while 
\(W_{\mathrm{PINN}}\) and the certified 
local quadratic set remain fixed.

\subsection{Algorithm of \blip}
\label{sec:blip-algorithm}

Algorithms~\ref{alg:blip-local} and~\ref{alg:blip-outer} give 
the local and outer certificate searches, respectively. 

\paragraph{Partitioned Local Verification.}
Algorithm~\ref{alg:blip-local} searches for a verified local level
\(c_2\) while maintaining unresolved cells in \(\mathcal A\).
For each candidate level, \textsc{Enclose} constructs certified controller
abstractions and QCs, and \textsc{LocalCheck} sequentially applies the
generator upper-bound test and QC-constrained radial
query~\eqref{eq:blip-smt-query}
(lines~\ref{line:local-init}--\ref{line:local-initial-check}).
Remaining cells undergo propagation-aware refinement
using~\eqref{eq:local-refinement-score}, with Direct-SMT
fallback~\eqref{eq:local-direct-fallback} for cells still unresolved at the
refinement limit
(lines~\ref{line:local-refine-begin}--\ref{line:local-filter}).
\blip reduces \(c_2\) and retries only if fallback leaves cells unresolved.
It returns a certified level once all cells are discharged,
or \textsc{unknown} when no candidate remains.

\begin{algorithm}[!ht]
\caption{Partitioned local certificate search}
\label{alg:blip-local}
\scriptsize
\begin{algorithmic}[1]
\setlength{\itemsep}{0pt}
\REQUIRE Stochastic \ncs \(\mathcal M\), quadratic-certificate 
matrix \(P\), candidate local levels \(\mathcal C_2\), 
local partition parameters \(\myvec{q}_{\mathrm{loc}}\),
initial Bernstein orders \(\myvec{N}_0\), 
maximum refinement iterations \(R\). 
\ENSURE Verified level \(c_2\), or \textsc{unknown}.

\STATE \label{line:local-init} Set \(c_2\gets\max\mathcal C_2\).
\REPEAT
    \STATE \label{line:local-split}
    \(\mathcal A\gets
    \textsc{Split}(V_P^{c_2},\myvec{q}_{\mathrm{loc}})\).
    \STATE \label{line:local-enclose}
    Construct the controller enclosure and QCs: \(\textsc{Enclose}(\mathcal A,P,\myvec{N}_0)\). 
    \STATE \label{line:local-initial-check}
    \(\mathcal A\gets
    \textsc{LocalCheck}(\mathcal A,c_2)\), \(r\gets0\). 

    \WHILE{\(\mathcal A\neq\emptyset\) and \(r<R\)}\label{line:local-refine-begin}
        \STATE \label{line:local-refine}
        Raise orders and rebuild enclosures and QCs: \(\textsc{Refine}(\mathcal A,P)\).
        \STATE \label{line:local-recheck}
        \(\mathcal A\gets
        \textsc{LocalCheck}(\mathcal A,c_2)\), 
        \(r\gets r+1\). 
    \ENDWHILE\label{line:local-refine-end}

    \IF{\(\mathcal A\neq\emptyset\)}\label{line:local-fallback-begin}
        \STATE \label{line:local-direct}
        \(\{d_j\}\gets
        \textsc{DirectCheck}(\mathcal A,c_2)\).
        \STATE \label{line:local-filter}
        \(\mathcal A\gets
        \{D_j\in\mathcal A\mid d_j\neq\textsc{unsat}\}\).

        \IF{\(\mathcal A\neq\emptyset\)}
            \STATE \label{line:local-shrink}
            \(c_2\gets\textsc{Shrink}(c_2,\mathcal C_2)\).
        \ENDIF
    \ENDIF
\UNTIL{\(\mathcal A=\emptyset\) or \(c_2=\bot\)}\label{line:local-stop}

\IF{\(c_2=\bot\)}\label{line:local-result-begin}
    \STATE \textbf{return} \textsc{unknown}.
\ELSE
    \STATE \textbf{return} \(c_2\).
\ENDIF\label{line:local-result-end}
\end{algorithmic}
\end{algorithm}

\paragraph{Outer Verification.}
Algorithm~\ref{alg:blip-outer} searches for outer levels
\(\beta_1,\beta_2\) while keeping the verified local certificate and
\(W_{\mathrm{PINN}}\) fixed. Its acceptance predicate combines the nesting and
domain-containment requirements~\eqref{eq:patching-objective} with outer
generator verification via~\eqref{eq:outer-smt-query}
or~\eqref{eq:outer-direct-fallback} on every cell.
\textsc{BinarySearch} adjusts the levels until a verified pair is found
or the prescribed search tolerance is reached.
The algorithm returns the probability lower
bound~\eqref{eq:blip-attraction-lower-bound}, or \textsc{unknown} if the
search fails.

\begin{algorithm}[!ht]
\caption{Outer PINN certificate search}
\label{alg:blip-outer}
\scriptsize
\begin{algorithmic}[1]
\setlength{\itemsep}{0pt}
\REQUIRE \(\mathcal M\), 
verified local sublevel \(V_P^{c_2}\), 
outer PINN certificate candidate \(W_{\mathrm{PINN}}\), 
verification domain \(\mathcal D\), 
inner local level \(c_1\in(0,c_2)\), 
generator-decrease margin \(\zeta>0\),
search intervals \(\mathcal I_1,\mathcal I_2\) for \(\beta_1,\beta_2\), 
level-search tolerance \(\varepsilon_{\mathrm{level}}\). 
\ENSURE \(\underline{\alpha}_{\mathcal M}\), or \textsc{unknown}.

\STATE \label{line:outer-predicate-begin} \(q_{\mathrm{level}}(\beta_1,\beta_2)\gets
(0<\beta_1<\beta_2)\ \wedge\
(\textsc{InnerCheck}(W_{\mathrm{PINN}},V_P,\beta_1,c_1)
=\textsc{unsat})\)
\STATE \(\hspace{1.5em}\wedge\
(\textsc{ContainCheck}(V_P,W_{\mathrm{PINN}},c_2,\beta_2)
=\textsc{unsat})\)
\STATE \label{line:outer-predicate-end} \(\hspace{1.5em}\wedge\
\bigl(W_{\mathrm{PINN}}^{\beta_2}\subseteq\mathcal D\bigr)
\ \wedge\
(\textsc{OuterCheck}(\mathcal M,W_{\mathrm{PINN}},
\beta_1,\beta_2,\zeta)=\textsc{unsat})\).
\STATE \label{line:outer-search} \((\beta_1,\beta_2)\gets
\textsc{BinarySearch}(q_{\mathrm{level}},
\mathcal I_1,\mathcal I_2,\varepsilon_{\mathrm{level}})\).
\IF{\((\beta_1,\beta_2)=\bot\)}\label{line:outer-failure-begin}
    \STATE \textbf{return} \textsc{unknown}.
\ENDIF\label{line:outer-failure-end}
\STATE \label{line:outer-bound} \(\underline{\alpha}_{\mathcal M}\gets
\textsc{ConstructBound}(V_P,W_{\mathrm{PINN}},c_1,c_2,
\beta_1,\beta_2)\) using
\eqref{eq:blip-attraction-lower-bound}.
\STATE \label{line:outer-return} \textbf{return} \(\underline{\alpha}_{\mathcal M}\).
\end{algorithmic}
\end{algorithm}

\begin{theorem}[Soundness of \blip]
\label{thm:blip-soundness}
Let Assumption~\ref{ass:origin} hold and let \(W_{\mathrm{PINN}}\) be
the candidate defined in Section~\ref{sec:pinn}. Suppose that the 
controller enclosures constructed by \blip satisfy 
\eqref{eq:blip-controller-decomposition}
and the interval enclosures of \(T_{\pi,j}\) are certified 
on their respective cells. If 
Algorithms~\ref{alg:blip-local} and~\ref{alg:blip-outer} successfully 
return \(c_2\) and \(\underline{\alpha}_{\mathcal M}\), 
respectively, then 
\(
\underline{\alpha}_{\mathcal M}(\myvec{x})
\le
\alpha_{\mathcal M}(\myvec{x}),
\, 
\forall\myvec{x}\in\mathcal D
\). 
Consequently, for every \(p\in[0,1]\), the induced set 
\(
C_p:=\left\{
\myvec{x}\in\mathcal D
\;\middle|\;
\underline{\alpha}_{\mathcal M}(\myvec{x})\ge p
\right\}
\) 
satisfies 
\[
\mathsf{Verify}_p(\mathcal M,C_p),
\qquad\text{equivalently}\qquad
C_p\subseteq\mathcal R_p(\mathcal M).
\]
\end{theorem}

\begin{proof}
Successful return of Algorithm~\ref{alg:blip-local} verifies each retained
cell by a certified generator upper bound \(U_j<0\), the QC-constrained
query~\eqref{eq:blip-smt-query}, or the Direct-SMT
fallback~\eqref{eq:local-direct-fallback}.
These imply decrease by Lemma~\ref{lem:generator-upper-bound},
Proposition~\ref{prop:blip-local-certificate}, or exact verification,
respectively. Lemma~\ref{lem:partition-soundness}
establishes~\eqref{eq:local-verification-objective}. 

Successful return of Algorithm~\ref{alg:blip-outer} verifies all
containments in~\eqref{eq:patching-objective} and every outer cell
by~\eqref{eq:outer-smt-query} or~\eqref{eq:outer-direct-fallback}.
Lemma~\ref{lem:generator-upper-bound} and partition coverage establish
\eqref{eq:outer-verification-objective}.
The conclusion follows from Theorem~\ref{thm:pinn-composition}.

\end{proof}

\section{Experiments}\label{sec:exp}
\begingroup

We evaluate \blip by addressing the following research 
questions. 

\noindent\textbf{RQ1 (\proa Certification).}
Can \blip certify p-ROA inner approximations for 
stochastic \ncss with nonsmooth neural controllers? 

\noindent\textbf{RQ2 (Efficiency of Bernstein-Based Verification).}
Does the Bernstein controller abstraction 
reduce the cost of 
verifying the local and outer 
generator conditions compared with 
Direct-SMT verification?

\noindent\textbf{RQ3 (Refinement Effectiveness).}
Does propagation-aware Bernstein refinement 
improve local verification efficiency over 
non-propagation-aware strategies?

\subsection{Experimental Setup}\label{sec:exp-setup}

\paragraph{Benchmarks.}
We evaluate five stochastic \ncs benchmarks: Rev.\ VDP (2D),
Pendulum (2D), Hopf (2D), Coupled Rev.\ VDP (6D), and
Stoch.\ DI (4D)~\cite{pang2022human}.
Following~\cite{rompala2007dynamics}, Coupled Rev.\ VDP couples
three stochastic reversed Van der Pol oscillators.
All benchmarks satisfy Assumption~\ref{ass:origin} and use fixed,
fully connected ReLU controllers (Table~\ref{tab:benchmarks}). RQ3 uses
a \(2\!-\!16\!-\!16\!-\!1\) controller for Pendulum.
The \(W_{\mathrm{PINN}}\) candidates use \(\tanh\) for Hopf and
polynomial activations elsewhere. Their nonnegativity on \(\mathcal D\)
is certified by homogeneity and boundary \textsc{unsat} checks for
homogeneous polynomial candidates, and interval-Hessian and
Taylor--Bernstein verification for the \(\tanh\) candidate.

\begin{table}[t]
\centering
\caption{\(n\), \(m\), and \(d\) denote the 
dimensions of the state \(\myvec{x}\), control input \(u\), 
and Brownian motion \(B_t\), respectively. The architecture 
lists the input, hidden, and output layer widths.}
\label{tab:benchmarks}
\begin{tabular*}{\linewidth}{@{\extracolsep{\fill}}lcc@{}}
\toprule
Benchmark & \((n,m,d)\) & Architecture \\
\midrule
Rev.\ VDP (2D)
& \((2,1,1)\)
& \(2\!-\!32\!-\!32\!-\!32\!-\!1\) \\
Hopf (2D)
& \((2,1,1)\)
& \(2\!-\!16\!-\!16\!-\!1\) \\
Pendulum (2D)
& \((2,1,1)\)
& \(2\!-\!32\!-\!32\!-\!32\!-\!1\) \\
Coupled Rev.\ VDP (6D)
& \((6,1,1)\)
& \(6\!-\!16\!-\!16\!-\!1\) \\
Stoch.\ DI (4D)
& \((4,2,2)\)
& \(4\!-\!12\!-\!2\) \\
\bottomrule
\end{tabular*}
\end{table}
\paragraph{Verification Settings.} 
The local and outer partitions contain 900 and
2500 cells, respectively, except for Coupled Rev.\ VDP, 
which uses 4096 cells in each region. 
Local Bernstein refinement
uses the order sequence \((2,4)\) in RQ1.
RQ2 uses order 2 without refinement. 
RQ3 starts at order 1 and increases selected orders to 4.

\paragraph{Implementation and Hardware.}
All experiments are conducted 
on a server with 40 Intel Xeon 
Silver 4210 CPU cores and 64~GB of memory. 
\blip is implemented
in Python~3.8. SMT queries use dReal~4.21 with precision
\(10^{-6}\)~\cite{gao2013dreal}. Verification runs with
12 parallel workers. 
The whole-task timeout is \(10^{6}\)~s for all experiments.

\subsection{\proa Certification}
\label{sec:exp-rq1}

This experiment evaluates whether 
\blip can complete 
\proa certification for stochastic \ncss with
nonsmooth neural controllers. 
For each benchmark, we apply the local and outer 
certificate searches in Algorithms~\ref{alg:blip-local} 
and~\ref{alg:blip-outer} to verify the conditions 
in~\eqref{eq:local-verification-objective}--\eqref{eq:patching-objective}. 
Fig.~\ref{fig:rq1-certificates} shows the formally 
verified nesting in~\eqref{eq:patching-objective}. 
For Coupled Rev.\ VDP (6D) and Stoch.\ DI (4D), the plots show 2D
coordinate slices, while certification uses the full six- and
four-dimensional state spaces, respectively. 
By Theorem~\ref{thm:blip-soundness}, 
the verified conditions establish 
certified inner approximations 
\(C_p\subseteq\mathcal R_p(\mathcal M)\) 
for every \(p\in[0,1]\). At the probability 
thresholds shown in Fig.~\ref{fig:rq1-certificates}, 
the ratio \(\mu(C_p)/\mu(V_P^{c_2})\), where \(\mu\) denotes area or
volume, ranges from 1.11 to 12.90 across the 
five benchmarks, demonstrating the benefit 
of combining local quadratic and outer PINN certificates. 
\blip thus certifies all five benchmarks (RQ1). 
\begin{figure}
\centering
\begin{subfigure}[t]{0.24\textwidth}
    \centering
    \includegraphics[width=0.875\linewidth]{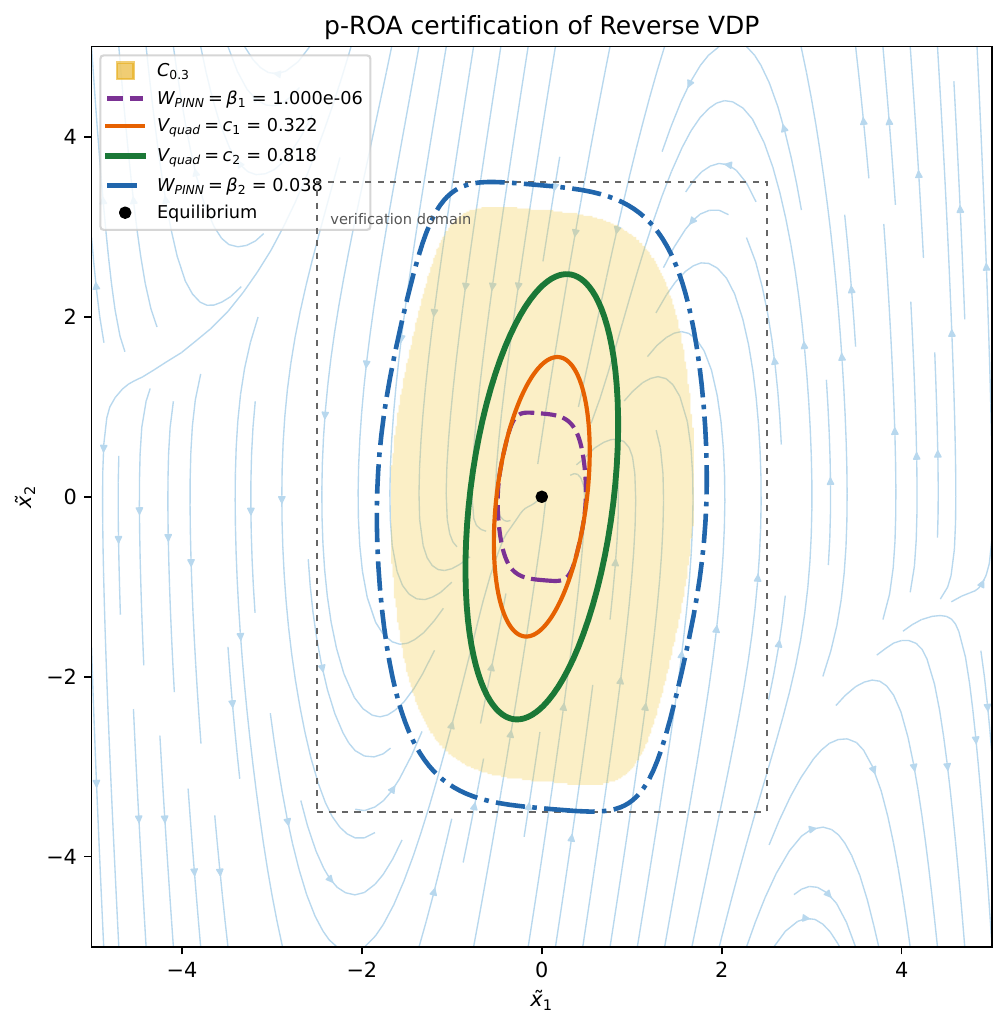}
    \caption{Rev.\ VDP.}
    \label{fig:rq1-vdp}
\end{subfigure}\hspace{0.0133\textwidth}%
\begin{subfigure}[t]{0.24\textwidth}
    \centering
    \includegraphics[width=0.875\linewidth]{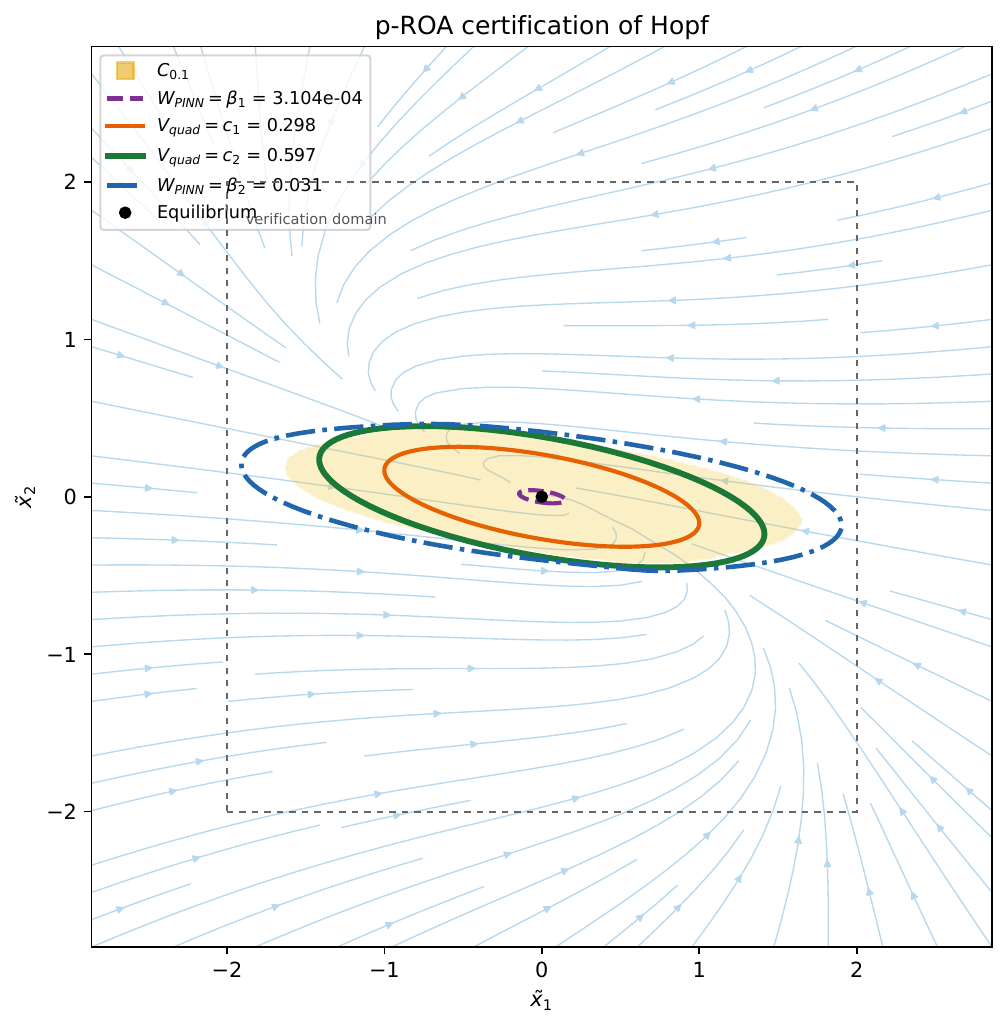}
    \caption{Hopf.}
    \label{fig:rq1-hopf}
\end{subfigure}\hspace{0.0133\textwidth}%
\begin{subfigure}[t]{0.24\textwidth}
    \centering
    \includegraphics[width=0.875\linewidth]{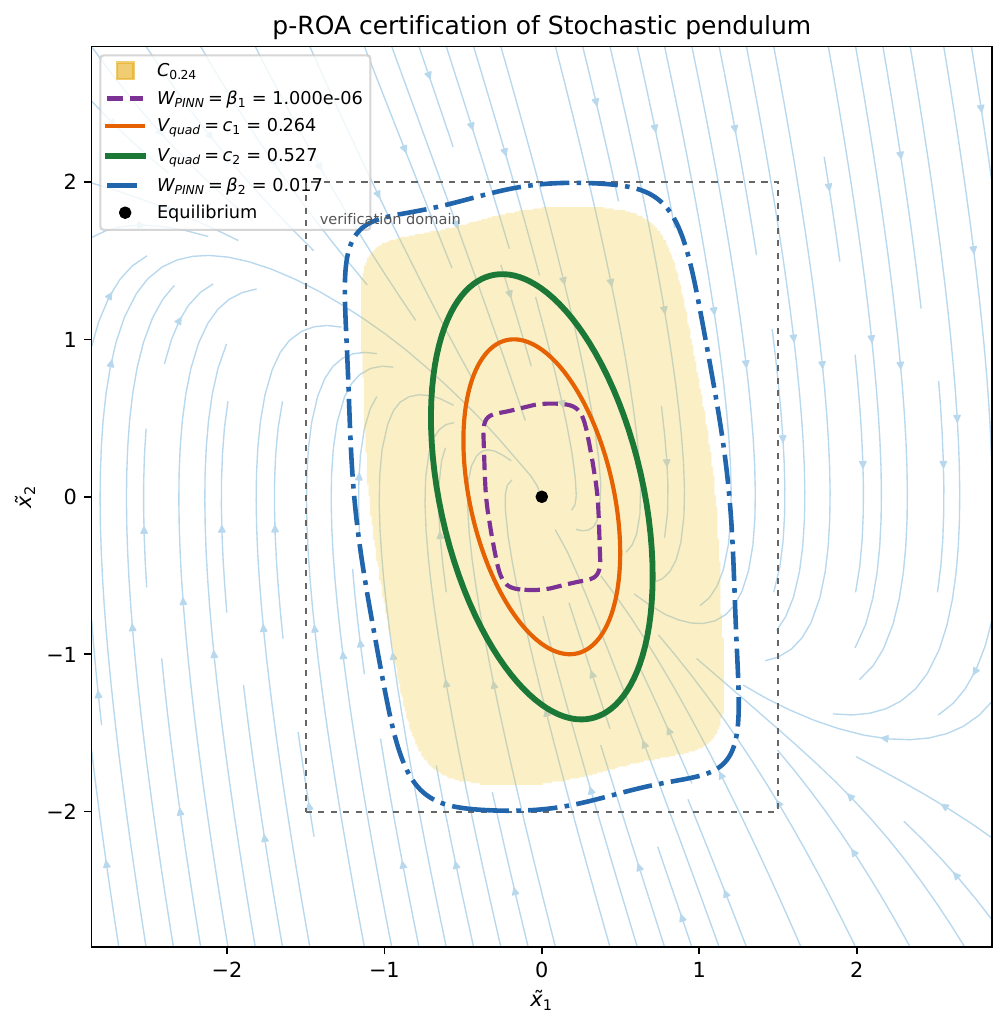}
    \caption{Pendulum.}
    \label{fig:rq1-pendulum}
\end{subfigure}
\par\medskip
\begin{subfigure}[t]{0.24\textwidth}
    \centering
    \captionsetup{justification=centering}
    \includegraphics[width=\linewidth]{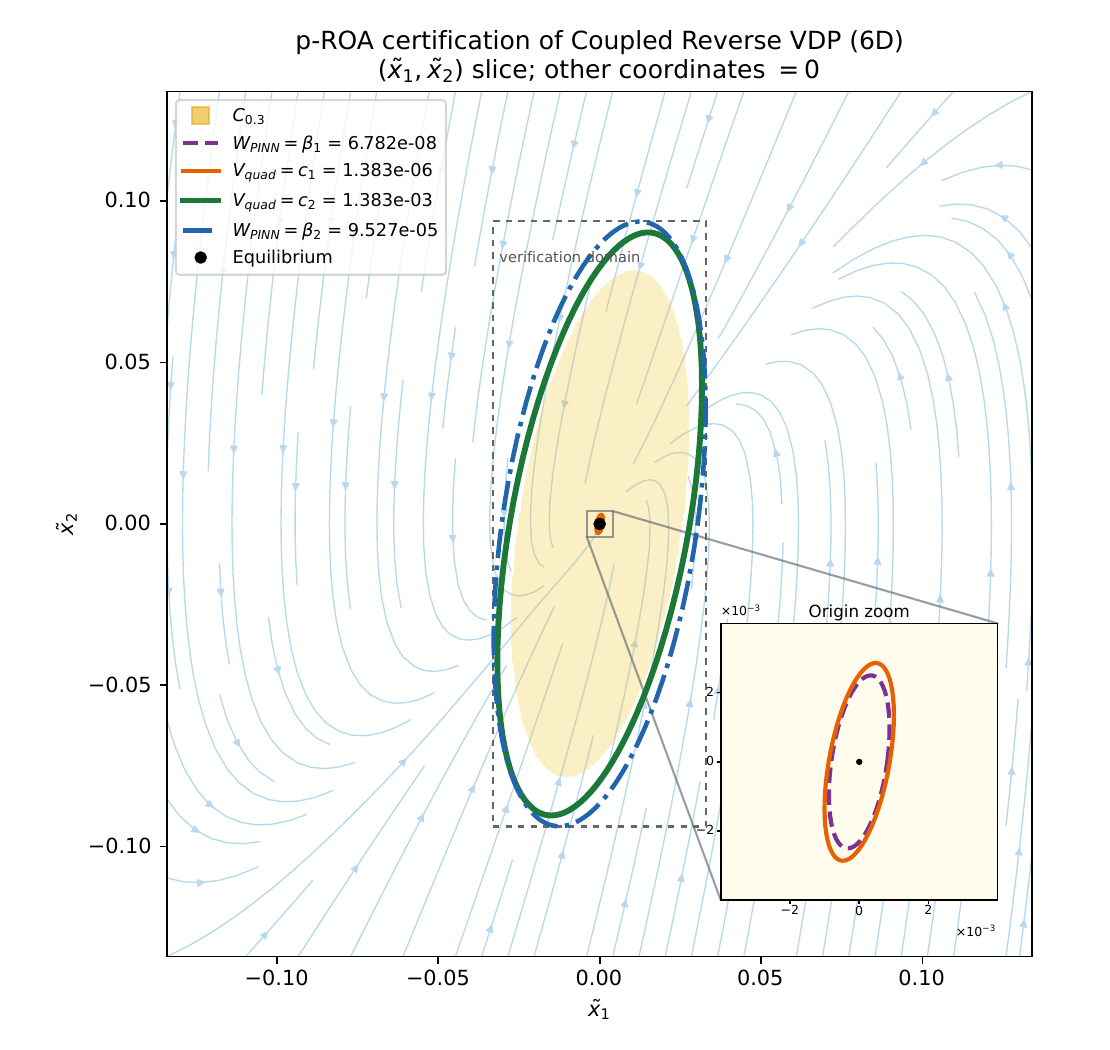}
    \caption{Coupled Rev.\ VDP:\\ \((\tilde{x}_1,\tilde{x}_2)\).}
    \label{fig:rq1-6d-x1-x2}
\end{subfigure}\hfill
\begin{subfigure}[t]{0.24\textwidth}
    \centering
    \captionsetup{justification=centering}
    \includegraphics[width=\linewidth]{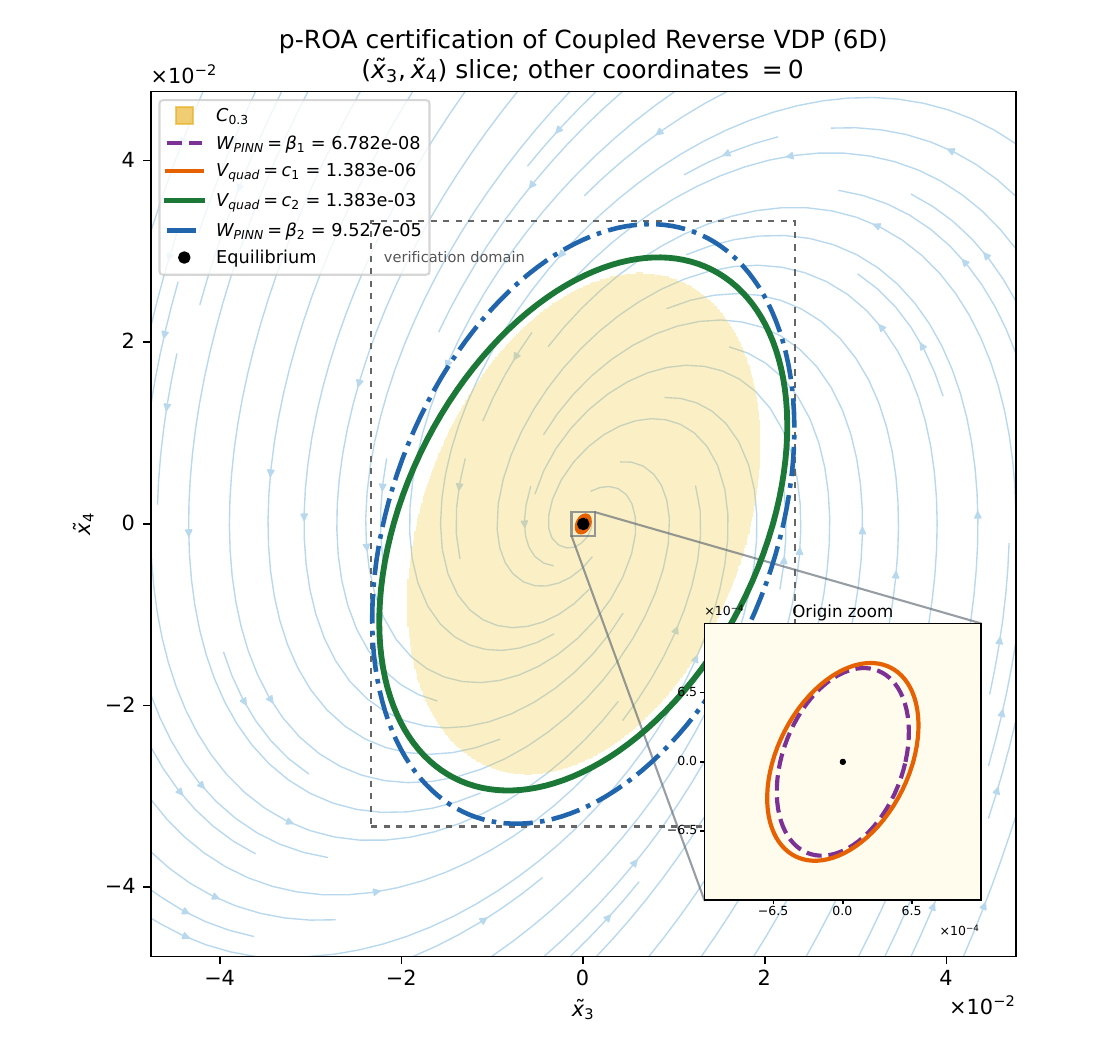}
    \caption{Coupled Rev.\ VDP:\\ \((\tilde{x}_3,\tilde{x}_4)\).}
    \label{fig:rq1-6d-x3-x4}
\end{subfigure}\hfill
\begin{subfigure}[t]{0.24\textwidth}
    \centering
    \captionsetup{justification=centering}
    \includegraphics[width=\linewidth]{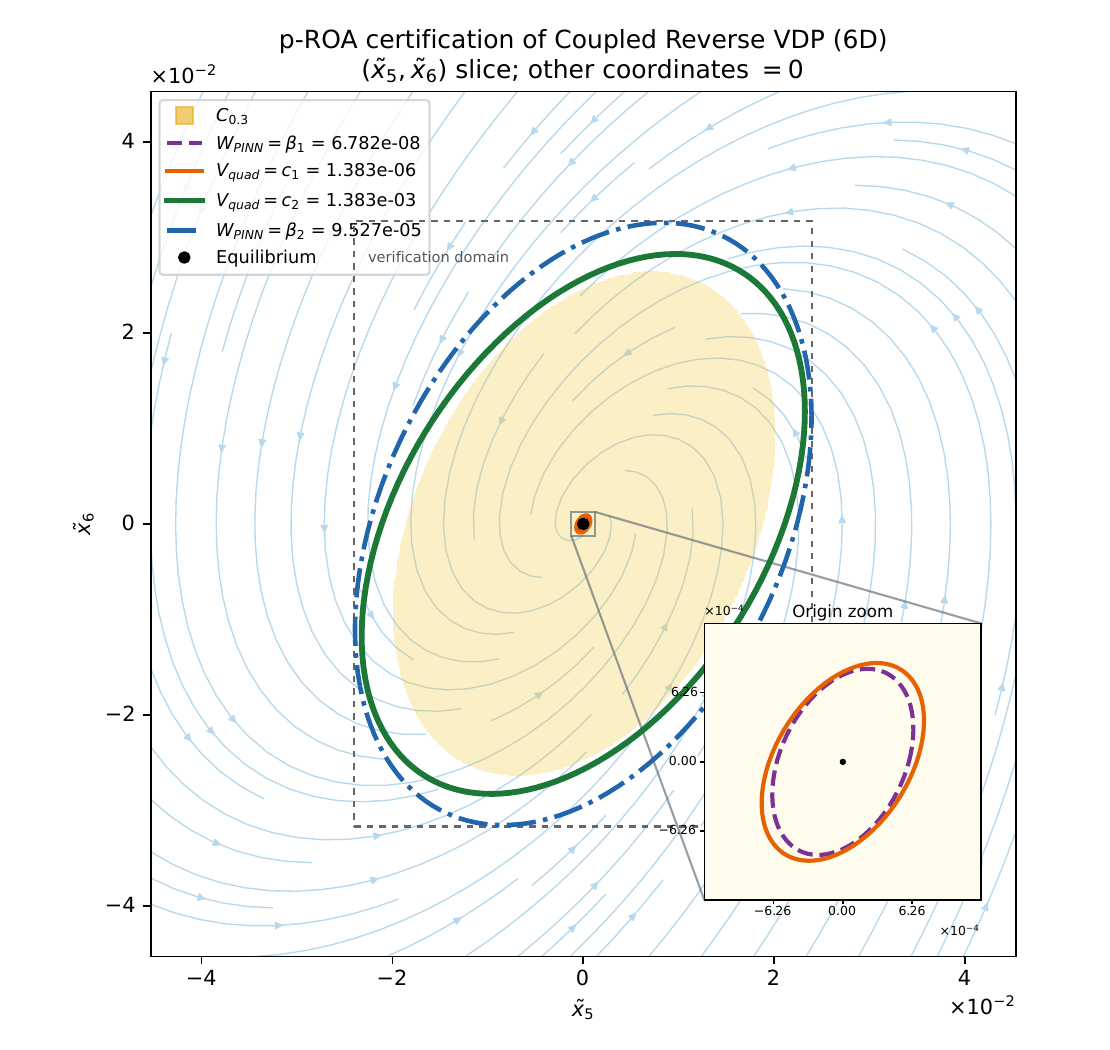}
    \caption{Coupled Rev.\ VDP:\\ \((\tilde{x}_5,\tilde{x}_6)\).}
    \label{fig:rq1-6d-x5-x6}
\end{subfigure}\hfill
\begin{subfigure}[t]{0.24\textwidth}
    \centering
    \captionsetup{justification=centering}
    \includegraphics[width=\linewidth]{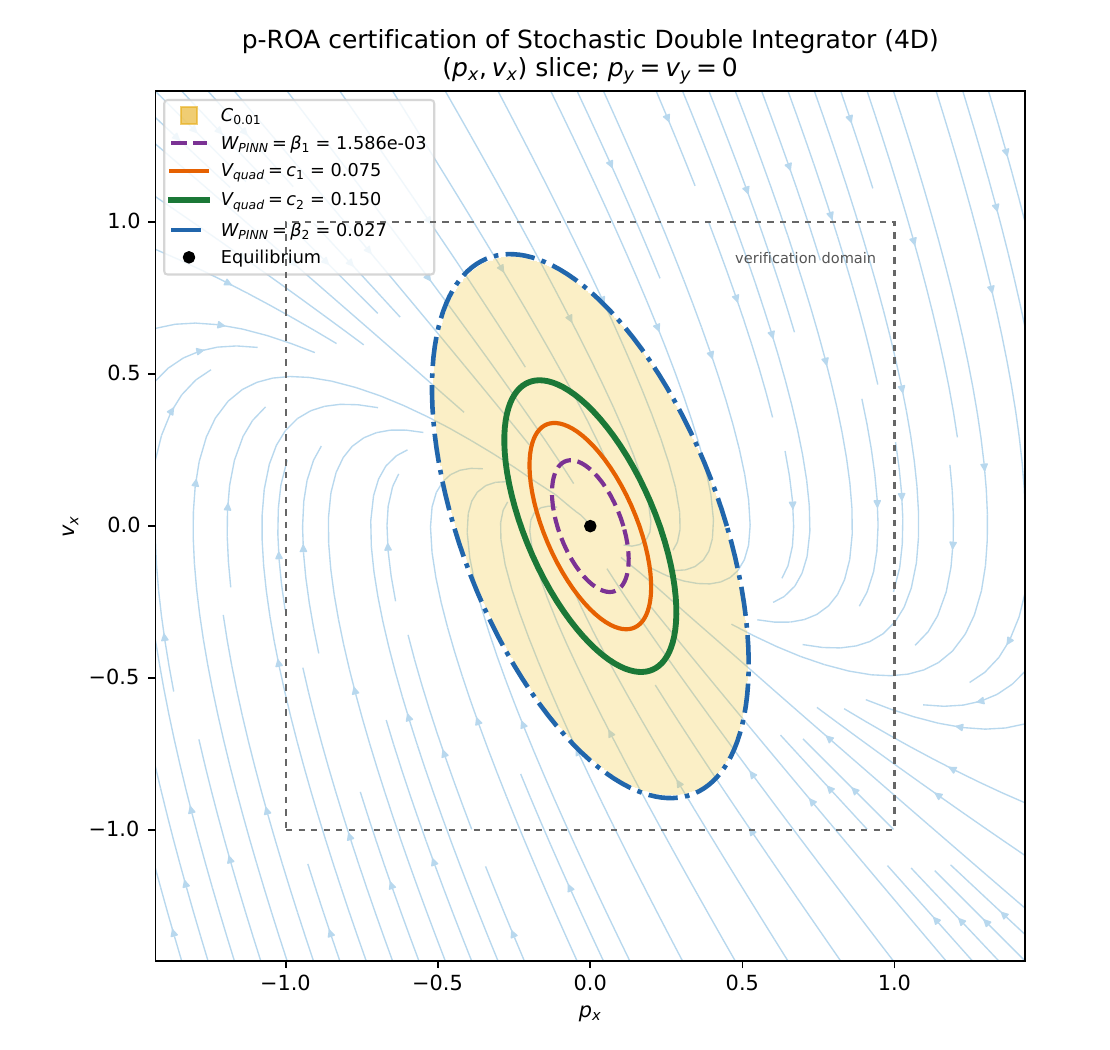}
    \caption{Stoch.\ DI (4D):\\ \((p_x,v_x)\).}
    \label{fig:rq1-di-px-vx}
\end{subfigure}
\caption{Local and outer certificate level sets for 
the three 2D benchmarks, three coordinate slices of 
Coupled Rev.\ VDP (6D), and one \((p_x,v_x)\) slice of 
Stoch.\ DI (4D). Unshown coordinates are fixed to zero. 
Purple dashed, orange solid, 
green solid, and blue dash-dotted curves denote 
\(W_{\mathrm{PINN}}=\beta_1\), \(V_P=c_1\), \(V_P=c_2\), and 
\(W_{\mathrm{PINN}}=\beta_2\), respectively. 
In the plots, \(V_{\mathrm{quad}}\) denotes \(V_P\), and
\(\tilde{x}_i\) denotes the corresponding component of the
origin-centered state \(\myvec{x}\). 
The gray dashed rectangle denotes the verification domain
\(\mathcal D\). Shading denotes the \(C_p\) 
induced by the probability lower bound.}
\Description{Seven panels show nested local 
and outer certificate level sets within dashed 
rectangular verification domains, with shaded 
certified p-ROA inner approximations. The first 
row shows the three two-dimensional benchmarks. 
The second row shows three coordinate slices of 
the six-dimensional coupled reversed Van der Pol 
benchmark and the position-velocity slice in the 
x direction of the four-dimensional stochastic 
double integrator. All unshown 
coordinates are fixed to zero.}
\label{fig:rq1-certificates}
\end{figure}

\subsection{Efficiency of Bernstein-Based Verification}
\label{sec:exp-rq2}
This experiment compares
\blip and Direct-SMT on identical local and outer partitions.
\blip uses Bernstein order 2 throughout the comparison.
Direct-SMT checks every cell using 
the original controller via~\eqref{eq:local-direct-fallback} 
or~\eqref{eq:outer-direct-fallback}. 
The total verification times for \blip are 
\(t_B+t_R+t_F\) for local verification and
\(t_B+t_F\) for outer verification. Both are compared against the
corresponding Direct-SMT time \(t_D\). 

\begin{table}[t]
\centering
\begin{threeparttable}
\caption{Efficiency of Bernstein-based
and Direct-SMT verification. 
\(N_B\) counts all cells certified by \blip, including fallback. 
Parentheses give the number \(N_{\mathrm{miss}}\) of 
cells unresolved by the generator upper-bound check. 
\(N_R\) counts additional cells certified by the 
QC-constrained radial query. 
\(t_B\) is upper-bound 
stage wall time, including abstraction. 
\(t_R\) is QC-constrained radial verification wall time, 
including construction and SMT. 
\(t_F\) is Direct-SMT fallback time. 
\(N_D,t_D\) are full-task Direct-SMT 
results. Times are in seconds.}
\label{tab:rq2-results}
\small
\setlength{\tabcolsep}{3pt}
\begin{tabular*}{\linewidth}{@{\extracolsep{\fill}}llrrrrrrr@{}}
\toprule
\multicolumn{1}{c}{\multirow{2}{*}{Benchmark}}
& \multicolumn{1}{c}{\multirow{2}{*}{Region}}
& \multicolumn{5}{c}{\blip}
& \multicolumn{2}{c}{Direct-SMT} \\
\cmidrule(lr){3-7}\cmidrule(l){8-9}
& & \(N_B(N_{\mathrm{miss}})\) & \(N_R\) & \(t_B\)
& \(t_R\) & \(t_F\) & \(N_D\) & \(t_D\) \\
\midrule
\multirow{2}{*}{Rev.\ VDP (2D)}
& Local & 900 (4) & 4 & 12.22 & 0.61 & 0.00
& 900 & 452.51 \\
& Outer & 2500 (1) & / & 575.12 & / & 0.049
& 2500 & 1271.79 \\
\midrule
\multirow{2}{*}{Hopf (2D)}
& Local & 900 (4) & 1
& 4.68 & 32.38 & 0.05 & 900 & 707.67 \\
& Outer & 2500 (1) & / & 379.67 & / & 0.020
& 2500 & 689.20 \\
\midrule
\multirow{2}{*}{Pendulum (2D)}
& Local & 900 (4) & 0 & 18.46 & 3.36 & 3.74
& 900 & 468.09 \\
& Outer & 2500 (1) & / & 631.64 & / & 0.026
& 2500 & 855.12 \\
\midrule
\multirow{2}{*}{\makecell[l]{Coupled Rev.\\VDP (6D)}}
& Local & 4096 (64) & 64
& 90.04 & 60.45 & 0.00
& 4032\tnote{\textdagger} & \(\ge10^{6}\) \\
& Outer & 4096 (80) & / & 25240.82 & / & 34730.25
& 104\tnote{\textdagger} & \(\ge10^{6}\) \\
\midrule
\multirow{2}{*}{Stoch.\ DI (4D)}
& Local & 900 (12) & 12
& 0.22 & 10.32 & 0.00 & 900 & 37.00 \\
& Outer & 2500 (2) & / & 117.63 & / & 0.069
& 2500 & 249.43 \\
\bottomrule
\end{tabular*}
\begin{tablenotes}[flushleft]
\footnotesize
\item[\textdagger] Partial verified-cell count at termination.
\end{tablenotes}
\end{threeparttable}
\end{table}

Table~\ref{tab:rq2-results} shows that BLIP 
completes all local and outer tasks. 
The QC-constrained radial query~\eqref{eq:blip-smt-query} 
certifies 81 of the 88 local cells 
unresolved by the generator upper-bound check, 
with Direct-SMT fallback discharging the 
remaining seven. 
On the four benchmarks for which both methods complete both tasks,
\blip achieves speedups of \(3.51\)--\(35.27\times\) for local
verification and \(1.35\)--\(2.21\times\) for outer verification.
On Coupled Rev.\ VDP (6D), \blip certifies
all 4096 cells in each region in 150.49~s (local) and 59971.07~s (outer).
Direct-SMT verifies 4032 local cells and 104 outer cells before the
\(10^{6}\)~s whole-task timeout.
For the 6D outer task, only 80 cells (\(1.95\%\)) 
require Direct-SMT fallback, yet they account for 
$57.9\%$ of total runtime, revealing fallback 
as the dominant remaining bottleneck (RQ2).

On the origin-containing cells selected for Table~\ref{tab:rq2-paired},
QC-constrained radial verification achieves a 28.3-fold speedup on
Rev.\ VDP and certifies all 64 cells on Coupled Rev.\ VDP (6D) in 60.45~s.
Direct-SMT certifies none of those 64 cells within the \(10^6\)~s timeout.
Direct-SMT remains competitive on Hopf and Stoch.\ DI, consistent with
their relatively fixed ReLU activation patterns in the selected cells.
Removing the incremental QCs prevents certification by the radial query
on every selected cell, showing the role of state--remainder coupling.

\begin{table}[t]
\centering
\begin{threeparttable}
\caption{Near-equilibrium verification efficiency and QC ablation.
Selected cells contain the origin and pass~\eqref{eq:blip-smt-query}
after the generator upper-bound check leaves them unresolved. \(N_R,t_R\) and \(N_D,t_D\)
report certified-cell counts and times (s) for the radial query and
Direct-SMT, respectively. \(N_R^{\mathrm{noQC}}\) counts cells certified
by the radial query with the incremental QCs removed.}
\label{tab:rq2-paired}
\small
\setlength{\tabcolsep}{4pt}
\begin{tabular*}{\linewidth}{@{\extracolsep{\fill}}lrrrrr@{}}
\toprule
Benchmark & \makecell{\(N_R\)}
& \makecell{\(t_R\)}
& \makecell{\(N_D\)}
& \makecell{\(t_D\)}
& \makecell{\(N_R^{\mathrm{noQC}}\)} \\
\midrule
Rev.\ VDP (2D) & 4 & 0.61 & 4 & 17.28 & 0 \\
Hopf (2D) & 1 & 0.07 & 1 & 0.02 & 0 \\
Pendulum (2D) & 0 & \textemdash & \textemdash & \textemdash & 0 \\
\makecell[l]{Coupled Rev.\\VDP (6D)} & 64
& 60.45 & 0 & \(\ge10^{6}\)\tnote{*} & 0 \\
Stoch.\ DI (4D) & 4 & 0.01 & 4 & 0.01 & 0 \\
\bottomrule
\end{tabular*}
\begin{tablenotes}[flushleft]
\footnotesize
\item[*] Direct-SMT certified no selected cells 
within the \(10^{6}\)~s whole-task timeout. 
\item[] Pendulum has no selected cells.
\end{tablenotes}
\end{threeparttable}
\end{table}

\subsection{Effectiveness of Propagation-Aware Bernstein Refinement}
\label{sec:exp-rq3}
RQ3 compares Propagation-aware, All-node, and 
Random-node refinement on identical local cells. 
All-node refines every refinable node, while 
Random-node uniformly samples nodes under the 
same per-cell and per-iteration budget as 
Propagation-aware. All strategies start at 
Bernstein order 1 and refine unresolved cells 
to order 4, with Direct-SMT fallback disabled. 
Random-node results are averaged over five seeds.

\begin{table}[!t]
\centering
\begin{threeparttable}
\caption{Bernstein refinement with QC-constrained 
radial verification, starting at 
order 1 and increasing orders to 4.
\(N_{\mathrm{pending}}\) counts cells unresolved by the initial 
order-1 Bernstein-lifted local certificate search. 
\(N_U\) and \(N_R\) count pending cells first certified after refinement
by the generator upper-bound check and the QC-constrained radial query,
respectively. Refined nodes are summed across cells.
\(\Delta_{\mathrm{rem}}\) is the relative reduction in controller-output
remainders on pending cells. \(t_{\mathrm{tot}}\) is refinement wall time.}
\label{tab:rq3-results}
\small
\setlength{\tabcolsep}{3pt}
\begin{tabular*}{\linewidth}{@{\extracolsep{\fill}}llcccc@{}}
\toprule
Benchmark & Strategy & \((N_U,N_R,N_{\mathrm{pending}})\)
& \makecell{Refined\\nodes} & \(\Delta_{\mathrm{rem}}\) (\%) & \(t_{\mathrm{tot}}\) (s) \\
\midrule
\multirow{3}{*}{Pendulum}
& Propagation-aware & \((2,0,4)\)
& 109 & 46.99 & 1.57 \\
& All-node & \((2,0,4)\)
& 165 & 47.38 & 3.60 \\
& Random-node & \((1.4,0,4)\)
& 109 & 32.52 & 1.58 \\
\midrule
\multirow{3}{*}{Hopf}
& Propagation-aware & \((14,1,19)\)
& 967 & 49.46 & 1051.25 \\
& All-node & \((14,1,19)\)
& 1242 & 49.80 & 1250.08 \\
& Random-node & \((11,0.8,19)\)
& 967 & 44.11 & 1347.71 \\
\bottomrule
\end{tabular*}
\end{threeparttable}
\end{table}

\textbf{Remark 1.} 
At order 1, the QC-constrained radial query~\eqref{eq:blip-smt-query}
already certifies all unresolved cells on Rev.\ VDP (4 cells),
Coupled Rev.\ VDP (64 cells), and Stoch.\ DI (16 cells). 
Hence, only Pendulum and Hopf require refinement. 

In Table~\ref{tab:rq3-results}, Propagation-aware matches All-node on
Pendulum with two new certifications (\(N_U+N_R\)) out of four pending
cells, using 33.9\% fewer refined nodes and 56.4\% less time
(1.57 versus 3.60~s). 
On Hopf, both strategies certify 15 of 19 pending cells after 
refinement, while Propagation-aware uses 
22.1\% fewer refined nodes and 15.9\% less time. 
All-node's slightly larger remainder reductions do not increase 
these certification counts. 
Under matched refinement budgets, 
Propagation-aware achieves greater remainder 
reductions than Random-node on Pendulum ($46.99\%$ vs. $32.52\%$) 
and Hopf ($49.46\%$ vs. $44.11\%$), together with 
more new certifications (2 vs. 1.4 and 15 vs. 11.8). 
These results suggest that prioritizing nodes by 
their downstream influence allocates refinement 
effort more effectively than random selection. 
Together with the All-node comparison, they demonstrate 
that propagation-aware refinement can preserve 
certification effectiveness while reducing 
unnecessary refinement costs (RQ3).

\endgroup

\section{Conclusion}\label{sec:conclusion}
We present \blip, a sound p-ROA verifier for stochastic \ncss with
nonsmooth controllers. Composing Bernstein controller Taylor models with
the plant dynamics gives cellwise generator upper bounds for local
quadratic and outer PINN certificates. For local cells unresolved by
these bounds, including those containing the equilibrium, lifting the
controller remainder yields a smooth generator for radial second-order
verification. Network-derived incremental QCs retain true
state--remainder pairs and bound admissible remainders in proportion to
the distance from the equilibrium. Propagation-aware refinement raises
selected Bernstein orders locally. Direct-SMT checks cells still
unresolved in either stage. Verified certificates and level-set
containments yield attraction-probability lower bounds and certified
p-ROA inner approximations for the original controller.

\blip certifies all five benchmarks and is faster than Direct-SMT in all 
completed whole-task comparisons. In the fixed-order experiments, the 6D 
benchmark uses the largest partitions and takes the longest to verify. 
Direct-SMT fallback on the 80 outer cells left unresolved by the 
generator upper-bound test accounts for 57.9\% of its outer runtime. 
These results motivate tighter state-dependent remainder bounds, 
adaptive partitioning, and cost-aware refinement. An anonymized 
replication package is available at \url{https://anonymous.4open.science/r/BLIP-DD00/}. 

\clearpage
\bibliographystyle{splncs04}
\bibliography{references}

@article{liu2023modeling,
  author       = {Liu, Zhaobing and Peng, Kerui and Han, Lvpeng and Guan, Shengchuang},
  title        = {Modeling and control of robotic manipulators based on artificial neural networks: a review},
  journal      = {Iranian Journal of Science and Technology, Transactions of Mechanical Engineering},
  volume       = {47},
  number       = {4},
  pages        = {1307--1347},
  year         = {2023},
  publisher    = {Springer}
}

@article{saunders2024autonomous,
  author       = {Saunders, Jack and Saeedi, Sajad and Li, Wenbin},
  title        = {Autonomous aerial robotics for package delivery: A technical review},
  journal      = {Journal of Field Robotics},
  volume       = {41},
  number       = {1},
  pages        = {3--49},
  year         = {2024},
  publisher    = {Wiley Online Library}
}

@article{abu2022deep,
  author       = {Abu-Ali, Mohammad and Berkel, Felix and Manderla, Maximilian and Reimann, Sven and Kennel, Ralph and Abdelrahem, Mohamed},
  title        = {Deep learning-based long-horizon {MPC}: robust, high performing, and computationally efficient control for {PMSM} drives},
  journal      = {IEEE Transactions on Power Electronics},
  volume       = {37},
  number       = {10},
  pages        = {12486--12501},
  year         = {2022},
  publisher    = {IEEE}
}

@inproceedings{dai2021lyapunov,
  author       = {Dai, Hongkai and Landry, Benoit and Yang, Lujie and Pavone, Marco and Tedrake, Russ},
  title        = {Lyapunov-stable neural-network control},
  booktitle    = {Proceedings of Robotics: Science and Systems},
  year         = {2021},
  month        = jul,
  address      = {Virtual},
  doi          = {10.15607/RSS.2021.XVII.063}
}

@article{wu2023neural,
  author       = {Wu, Junlin and Clark, Andrew and Kantaros, Yiannis and Vorobeychik, Yevgeniy},
  title        = {Neural {Lyapunov} control for discrete-time systems},
  journal      = {Advances in Neural Information Processing Systems},
  volume       = {36},
  pages        = {2939--2955},
  year         = {2023}
}

@book{nisio2015stochastic,
  author       = {Nisio, Makiko},
  title        = {Stochastic Control Theory: Dynamic Programming Principle},
  series       = {Probability Theory and Stochastic Modelling},
  volume       = {72},
  edition      = {2},
  year         = {2015},
  publisher    = {Springer},
  doi          = {10.1007/978-4-431-55123-2}
}

@article{hafstein2018lyapunov,
  author       = {Hafstein, Sigurdur and Gudmundsson, Skuli and Giesl, Peter and Scalas, Enrico},
  title        = {Lyapunov function computation for autonomous linear stochastic differential equations using sum-of-squares programming},
  journal      = {Discrete and Continuous Dynamical Systems - B},
  volume       = {23},
  number       = {2},
  pages        = {939--956},
  year         = {2018}
}

@article{giesl2025piecewise,
  author       = {Giesl, Peter and Hafstein, Sigurdur and Pokkakkillath, Sareena},
  title        = {Piecewise quadratic {Lyapunov} functions for stochastic differential equations by linear programming},
  journal      = {Discrete and Continuous Dynamical Systems - B},
  volume       = {30},
  number       = {6},
  pages        = {2027--2050},
  year         = {2025},
  publisher    = {American Institute of Mathematical Sciences},
  doi          = {10.3934/dcdsb.2024148}
}

@article{liu2025physics,
  author       = {Liu, Jun and Meng, Yiming and Fitzsimmons, Maxwell and Zhou, Ruikun},
  title        = {Physics-informed neural network {Lyapunov} functions: {PDE} characterization, learning, and verification},
  journal      = {Automatica},
  volume       = {175},
  pages        = {112193},
  year         = {2025},
  publisher    = {Elsevier}
}

@inproceedings{liu2024lyznet,
  author       = {Liu, Jun and Meng, Yiming and Fitzsimmons, Maxwell and Zhou, Ruikun},
  title        = {{TOOL} {LyZNet}: A Lightweight {Python} Tool for Learning and Verifying Neural {Lyapunov} Functions and Regions of Attraction},
  booktitle    = {Proceedings of the 27th ACM International Conference on Hybrid Systems: Computation and Control},
  pages        = {1--8},
  year         = {2024},
  publisher    = {Association for Computing Machinery},
  address      = {New York, NY, USA},
  doi          = {10.1145/3641513.3650134}
}

@inproceedings{fazlyab2019efficient,
  author       = {Fazlyab, Mahyar and Robey, Alexander and Hassani, Hamed and Morari, Manfred and Pappas, George},
  title        = {Efficient and Accurate Estimation of {Lipschitz} Constants for Deep Neural Networks},
  booktitle    = {Advances in Neural Information Processing Systems},
  volume       = {32},
  pages        = {11427--11438},
  year         = {2019},
  publisher    = {Curran Associates, Inc.},
  address      = {Red Hook, NY, USA},
  url          = {https://papers.nips.cc/paper_files/paper/2019/hash/95e1533eb1b20a97777749fb94fdb944-Abstract.html}
}

@article{yin2022stability,
  author       = {Yin, He and Seiler, Peter and Arcak, Murat},
  title        = {Stability Analysis Using Quadratic Constraints for Systems With Neural Network Controllers},
  journal      = {IEEE Transactions on Automatic Control},
  volume       = {67},
  number       = {4},
  pages        = {1980--1987},
  year         = {2022},
  publisher    = {IEEE},
  doi          = {10.1109/TAC.2021.3069388}
}

@inproceedings{hashemi2021certifying,
  author       = {Hashemi, Navid and Ruths, Justin and Fazlyab, Mahyar},
  title        = {Certifying Incremental Quadratic Constraints for Neural Networks via Convex Optimization},
  booktitle    = {Proceedings of the 3rd Conference on Learning for Dynamics and Control},
  series       = {Proceedings of Machine Learning Research},
  volume       = {144},
  pages        = {842--853},
  year         = {2021},
  publisher    = {PMLR},
  url          = {https://proceedings.mlr.press/v144/hashemi21a.html}
}

@inproceedings{badings2025policy,
  author       = {Badings, Thom and Koops, Wietze and Junges, Sebastian and Jansen, Nils},
  title        = {Policy Verification in Stochastic Dynamical Systems Using Logarithmic Neural Certificates},
  booktitle    = {International Conference on Computer Aided Verification (CAV)},
  pages        = {349--375},
  year         = {2025},
  publisher    = {Springer},
  address      = {Cham},
  doi          = {10.1007/978-3-031-98679-6_16}
}

@inproceedings{zhi2024unifying,
  author       = {Zhi, Dapeng and Wang, Peixin and Liu, Si and Ong, C-H Luke and Zhang, Min},
  title        = {Unifying qualitative and quantitative safety verification of {DNN}-controlled systems},
  booktitle    = {International Conference on Computer Aided Verification},
  pages        = {401--426},
  year         = {2024},
  organization = {Springer}
}

@article{neustroev2025neural,
  author       = {Neustroev, Grigory and Giacobbe, Mirco and Lukina, Anna},
  title        = {Neural continuous-time supermartingale certificates},
  journal      = {Proceedings of the AAAI Conference on Artificial Intelligence},
  volume       = {39},
  number       = {26},
  pages        = {27538--27546},
  year         = {2025}
}

@article{lechner2022stability,
  author       = {Lechner, Mathias and {\v{Z}}ikeli{\'c}, {\DJ}or{\dj}e and Chatterjee, Krishnendu and Henzinger, Thomas A},
  title        = {Stability verification in stochastic control systems via neural network supermartingales},
  journal      = {Proceedings of the AAAI Conference on Artificial Intelligence},
  volume       = {36},
  number       = {7},
  pages        = {7326--7336},
  year         = {2022}
}

@inproceedings{bai2022relu,
  author       = {Bai, Yuhan},
  title        = {{RELU}-function and derived function review},
  booktitle    = {SHS Web of Conferences},
  volume       = {144},
  pages        = {02006},
  year         = {2022},
  organization = {EDP Sciences}
}

@inproceedings{jiang2019target,
  author       = {Jiang, Tongtong and Cheng, Jinyong},
  title        = {Target recognition based on {CNN} with {LeakyReLU} and {PReLU} activation functions},
  booktitle    = {2019 International Conference on Sensing, Diagnostics, Prognostics, and Control (SDPC)},
  pages        = {718--722},
  year         = {2019},
  organization = {IEEE}
}

@book{mao2007stochastic,
  author       = {Mao, Xuerong},
  title        = {Stochastic differential equations and applications},
  year         = {2007},
  publisher    = {Elsevier}
}

@article{berz1998verified,
  author       = {Berz, Martin and Makino, Kyoko},
  title        = {Verified integration of {ODEs} and flows using differential algebraic methods on high-order {Taylor} models},
  journal      = {Reliable Computing},
  volume       = {4},
  number       = {4},
  pages        = {361--369},
  year         = {1998},
  publisher    = {Springer}
}

@article{makino2003taylor,
  author       = {Makino, Kyoko and Berz, Martin},
  title        = {Taylor models and other validated functional inclusion methods},
  journal      = {International Journal of Pure and Applied Mathematics},
  volume       = {6},
  pages        = {239--316},
  year         = {2003},
  publisher    = {Academic Publications}
}

@article{meng2024stochastic,
  author       = {Meng, Yiming and Liu, Jun},
  title        = {Stochastic {Lyapunov}-barrier functions for robust probabilistic reach-avoid-stay specifications},
  journal      = {IEEE Transactions on Automatic Control},
  volume       = {69},
  number       = {8},
  pages        = {5470--5477},
  year         = {2024},
  publisher    = {IEEE}
}

@article{zhang2022neural,
  author       = {Zhang, Jingdong and Zhu, Qunxi and Lin, Wei},
  title        = {Neural stochastic control},
  journal      = {Advances in Neural Information Processing Systems},
  volume       = {35},
  pages        = {9098--9110},
  year         = {2022}
}

@misc{camilli2000characterization,
  author       = {Camilli, Fabio and Loreti, Paola},
  title        = {A characterization of the domain of attraction for a locally exponentially stable stochastic system},
  howpublished = {Quaderno {IAC} No.~25},
  year         = {2000}
}

@inproceedings{su2025verifying,
  author       = {Su, Yun and De Sterck, Hans and Liu, Jun},
  title        = {Verifying probabilistic regions of attraction with neural {Lyapunov} functions for stochastic systems},
  booktitle    = {2025 IEEE 64th Conference on Decision and Control (CDC)},
  pages        = {6433--6438},
  year         = {2025},
  organization = {IEEE}
}

@inproceedings{huang2022polar,
  author       = {Huang, Chao and Fan, Jiameng and Chen, Xin and Li, Wenchao and Zhu, Qi},
  title        = {{POLAR}: A polynomial arithmetic framework for verifying neural-network controlled systems},
  booktitle    = {International Symposium on Automated Technology for Verification and Analysis (ATVA)},
  pages        = {414--430},
  year         = {2022},
  organization = {Springer}
}

@article{wang2023polar,
  author       = {Wang, Yixuan and Zhou, Weichao and Fan, Jiameng and Wang, Zhilu and Li, Jiajun and Chen, Xin and Huang, Chao and Li, Wenchao and Zhu, Qi},
  title        = {{POLAR-Express}: Efficient and precise formal reachability analysis of neural-network controlled systems},
  journal      = {IEEE Transactions on Computer-Aided Design of Integrated Circuits and Systems},
  volume       = {43},
  number       = {3},
  pages        = {994--1007},
  year         = {2024},
  publisher    = {IEEE},
  doi          = {10.1109/TCAD.2023.3331215}
}

@inproceedings{gao2013dreal,
  author       = {Gao, Sicun and Kong, Soonho and Clarke, Edmund M},
  title        = {{dReal}: An {SMT} solver for nonlinear theories over the reals},
  booktitle    = {International Conference on Automated Deduction},
  pages        = {208--214},
  year         = {2013},
  organization = {Springer}
}

@article{rompala2007dynamics,
  author       = {Rompala, Kevin and Rand, Richard and Howland, Howard},
  title        = {Dynamics of Three Coupled {Van der Pol} Oscillators with Application to Circadian Rhythms},
  journal      = {Communications in Nonlinear Science and Numerical Simulation},
  volume       = {12},
  number       = {5},
  pages        = {794--803},
  year         = {2007},
  doi          = {10.1016/j.cnsns.2005.08.002}
}

@article{pang2022human,
  author       = {Pang, Bo and Cui, Leilei and Jiang, Zhong-Ping},
  title        = {Human motor learning is robust to control-dependent noise},
  journal      = {Biological Cybernetics},
  volume       = {116},
  number       = {3},
  pages        = {307--325},
  year         = {2022},
  doi          = {10.1007/s00422-022-00922-z}
}

@book{steele2004cauchy,
  author       = {Steele, J. Michael},
  title        = {The {Cauchy--Schwarz} Master Class: An Introduction to the Art of Mathematical Inequalities},
  year         = {2004},
  publisher    = {Cambridge University Press},
  address      = {Cambridge, UK},
  doi          = {10.1017/CBO9780511817106}
}

@inproceedings{macqueen1967some,
  author       = {MacQueen, J.},
  title        = {Some Methods for Classification and Analysis of Multivariate Observations},
  booktitle    = {Proceedings of the Fifth Berkeley Symposium on Mathematical Statistics and Probability},
  volume       = {1},
  pages        = {281--297},
  year         = {1967},
  publisher    = {University of California Press},
  address      = {Berkeley, CA},
  url          = {https://projecteuclid.org/euclid.bsmsp/1200512992}
}

\end{document}